\documentclass[12pt, a4paper]{article}
\usepackage{graphicx}
\usepackage{amsmath}
\usepackage{amssymb}
\usepackage{amsfonts}
\usepackage{amsthm}
\usepackage{bm}
\usepackage{verbatim}
\usepackage{color}
\usepackage{xcolor}
\usepackage{cancel}
\usepackage[utf8]{inputenc}
\usepackage{hyperref}
\usepackage{overpic}
\usepackage[english]{babel}

\newcommand{\set}[2]{\{ \, #1 \mid #2 \, \}}

\renewcommand{\epsilon}{\varepsilon}

\newcommand{\Image}{\mathop{\mathrm{Im}}}
\newcommand{\Dom}{\mathop{\mathrm{Dom}}}
\newcommand{\restr}[2]{\left. #1 \right|_{#2}}

\newtheorem{theorem}{Theorem}
\newtheorem{corollary}{Corollary}
\newtheorem{lemma}{Lemma}
\newtheorem{claim}{Claim}
\newtheorem{definition}{Definition}

\newtheorem{proposition}{Proposition}

\title{Bounds on the transformation of reversible automata with multiple initial states to two-way reversible automata}
\author{Maria Radionova\thanks{Saint Petersburg University, 7/9 Universitetskaya nab., St. Petersburg, 199034 Russia}
}

\begin{document}
\sloppy

\maketitle

\begin{abstract}
State complexity of the transformation of one-way reversible finite automata with multiple initial states (MRFA) to two-way reversible automata (2RFA) is investigated. Upper bounds are obtained that are $2n$ for an arbitrary alphabet, and $2(n + 1) - \sqrt{6(n + 1)} + \frac{3}{2}$ for a one-symbol alphabet. A lower bound is obtained for the unary case which holds also for an arbitrary alphabet, that is $\frac{7}{6}n - O(n^{0.525})$ states are necessary in the worst case of transforming MRFA to 2RFA.
\end{abstract}

\section{Introduction}
Reversible automata are a model of reversible computation with finite memory. Studying reversible computation is important because, according to Landauer's principle~\cite{Landauer}, irreversible computers necessarily generate heat during work, and optimal energy efficiency could only be achieved with logically reversible devices. The first concepts of reversible automata were investigated by Pin~\cite{Pin1987} and Angluin~\cite{Angluin}. 

Another model of reversible computation has also attracted attention from the research community: unlike reversible automata, this model always reads the entire input and cannot halt prematurely. These are one-way permutation automata (1PerFA), first studied by Thierrin~\cite{Thierrin}; the class of languages they recognize is known as the class of \emph{group languages}.

There are also other reversible variants of classical automaton models. For example, two-way reversible automata (2RFA~\cite{KondacsWatrous}) can move in both directions along the input string, and their previous state can always be reconstructed from their current state and the last symbol read. Kondacs and Watrous~\cite{KondacsWatrous} showed that 2RFA recognize the same class of languages as two-way deterministic automata (2DFA). Recent investigations of reversibility also include a paper by Dartois et al.~\cite{Dartois_reversible_transducers}, which studied reversible transducers, and slightly later research by Dartois et al.~\cite{Dartois_reversible_transducers_with_pebbles}, devoted to reversible pebble transducers. Kutrib and Malcher~\cite{KutribMalcher_reversible_pushdown} studied reversible pushdown automata and their properties, including the fact that the family of languages recognized by these automata contains all regular languages and is contained in the class of context-free languages. Reversible queue automata have also been studied by Kutrib et al.~\cite{Kutrib_reversible_queue}, as have reversible graph-walking automata in the papers by Kunc and Okhotin~\cite{KuncOkhotin_reversible_graphwalking}, and by Martynova and Okhotin~\cite{MartynovaOkhotin}.

Many studies on reversible automata have been conducted, including investigation of their expressive power, that is, which families of languages are recognized by different automaton models. For example, Pin~\cite{Pin1987} showed that one-way reversible automata (1RFA) recognize strictly fewer languages than the classical one-way deterministic automata (1DFA). Radionova and Okhotin~\cite{RadionovaOkhotin_sPerFA} studied sweeping permutation automata (sPerFA) and proved that they have the same expressive power as 1PerFA. Kutrib and Malcher~\cite{KutribMalcher_multihead} defined a model of one-way reversible multihead automata and established a hierarchy of their expressive power with respect to the number of heads; whether these automata recognize all regular languages remains an open question. Kutrib and Wendlandt~\cite{KutribWendlandt_reversible_limited} investigated reversible $k$-limited automata and studied how their expressive power depends on the parameter $k$, the bound on the number of times each square of the tape can be rewritten. Radionova and Okhotin~\cite{RadionovaOkhotin_hierarchy} compared the expressive power of several models of reversible automata. These include 1PerFA, 1RFA, one-way reversible automata with a single accepting state (1RFA$_1$), sweeping reversible automata (sRFA), one-way reversible automata with multiple initial states (MRFA~\cite{Angluin,Pin1987}), and 2RFA.

If one automaton model is weaker than another, then every automaton of the first type can be transformed into an automaton of the second type recognizing the same language. Then, it is interesting to determine the complexity of such a transformation. The complexity of some transformations is particularly important because of its connections to major conjectures in computational complexity theory. Berman and Lingas~\cite{BermanLingas} showed that if the complexity classes L and NL are equal (every problem solvable in nondeterministic logarithmic space can also be solved deterministically in logarithmic space), then the transformation of a 2NFA into a 2DFA recognizing almost the same language has polynomial complexity. The connection between the complexity of transforming 2NFA into 2DFA and the inclusion of NL in the class of problems solvable in logarithmic space with polynomial-length advice (L/poly) has also been studied by Kapoutsis~\cite{Kapoutsis_NL_vs_L_poly}, and by Kapoutsis and Pighizzini~\cite{KapoutsisPighizzini_logspace}. So far, for the transformation of 2NFA into 2DFA, only an exponential upper bound and a polynomial lower bound are known. Another interesting question concerning transformations between two-way automata is the complexity of transforming 2DFA into 2RFA. Kunc and Okhotin~\cite{KuncOkhotin_unary_2RFA,KuncOkhotin_reversible_graphwalking} obtained an upper bound of $4n + 3$ states for an arbitrary alphabet and an upper bound of $2n + 5$ states for a unary alphabet, as well as a lower bound of $2n - 2$ states, which also holds in the unary case. In a recent paper by Lyubaev et al.~\cite{Lyubaev}, the lower bound for alphabets of exponential size was improved to $2n + \frac{2n}{\ln n + o(1)}$.

Researchers have devoted some attention to the complexity of transforming two-way automata into one-way automata. For example, Kapoutsis~\cite{Kapoutsis} has determined the exact complexity of several such transformations for classical automata models. The complexity of transforming 2DFA to 1NFA, as well as 2NFA to 1NFA, is ${2n \choose n + 1}$, the complexity of transforming 2DFA to 1DFA is $n(n^n + (n - 1)^n) + 1$, and the complexity of transforming 2NFA to 1DFA is $2^{n^2 - O(n)}$. In a recent paper, Lyubaev et al.~\cite{Lyubaev} determined the exact complexity of transforming 2RFA to 1DFA and established its asymptotics $O((\frac{n}{2})^{\frac{n}{2} + \frac{3}{2}})$.

Transforming one-way automata to two-way automata can be trivial, as is the case of simulating 1DFA by 2DFA. However, if the given one-way automaton has multiple initial states and the resulting two-way automaton is required to be reversible, the problem becomes interesting. Pin~\cite{Pin1987} showed that MRFA recognize a proper subset of the regular languages, which implies the strict inclusion of MRFA in 2RFA. Hence, the transformation of MRFA to 2RFA is possible. Notably, MRFA cannot always be transformed to sweeping reversible automata (sRFA), because the strict inclusion of sRFA into MRFA was proved by Radionova and Okhotin~\cite{RadionovaOkhotin_hierarchy} (in the unary case, these two models have the same expressive power). In the present paper, the complexity of transforming MRFA to 2RFA is investigated. In Section~\ref{section:upper-bound}, upper bounds of $2n$ states for an arbitrary alphabet and $2n - O(\sqrt{n})$ states for a unary alphabet are obtained. In Section~\ref{section:2RFA-to-sDFA-transformation}, a new bound on the complexity of transforming 2RFA over a unary alphabet into sDFA is obtained, where the transformation itself is based on the methods developed by Kunc and Okhotin~\cite{KuncOkhotin_unary_2DFA_to_sDFA,KuncOkhotin_2DFA_to_sDFA}. Using this bound, in Section~\ref{section:lower-bound}, a lower bound of $\frac{7}{6}n - O(n^{0.525})$ states on the complexity of transforming MRFA into 2RFA is obtained. This bound is proved for the unary case and therefore holds for any alphabet.

\section{Definitions}
In this paper, the state complexity of the transformation of one-way reversible automata with multiple initial states to two-way reversible automata is investigated. First of these models was investigated by Pin~\cite{Pin1987}.
\begin{definition}[Pin~\cite{Pin1987}]
    A one-way reversible automaton with multiple initial states (MRFA) is a quintuple $\mathcal{A} = (\Sigma, Q, Q_0, \delta, F)$ with
    \begin{itemize}
        \item the finite alphabet $\Sigma$,
        \item the finite set of states $Q$,
        \item the set of initial states $Q_0 \subseteq Q$,
        \item the injective and partially defined transition function $\delta_a \colon Q \to Q$ for each symbol $a \in \Sigma$,
        \item the set of accepting states $F \subseteq Q$.
    \end{itemize}
    The computation of an MRFA on a string $s = a_1a_2 \ldots a_k$ is a sequence of states $q_0$, $q_1$, \ldots, $q_\ell$, where $q_0 \in Q_0$, and $\ell \leqslant k$; and for each $i \in \{ 1, \ldots, \ell \}$, the equality $\delta(q_{i - 1}, a_i) = q_i$ holds. The MRFA either reads the input string $s$ to the end coming in a state $q_k$ or rejects it in the middle by an undefined transition in a state $q_\ell$ for $\ell < k$.
    
    A string $s$ is accepted by an MRFA, if there exists an accepting computation on $s$, that is, a computation in which the automaton reads $s$ to the end and comes in an accepting state $q_k \in F$.
\end{definition}

A model of two-way automata was first investigated by Rabin and Scott~\cite{RabinScott}.
\begin{definition}[Rabin and Scott~\cite{RabinScott}]
    A two-way deterministic automaton (2DFA) is a quintuple $\mathcal{A} = (\Sigma, Q, q_0, \delta, F)$ with
    \begin{itemize}
        \item the finite alphabet $\Sigma$ which does not contain the left end-marker (${\vdash}$) and the right end-maker (${\dashv}$),
        \item the finite set of states $Q$,
        \item the initial state $q_0 \in Q$,
        \item the partially defined transition function $\delta \colon Q \times (\Sigma \cup \{ {\vdash}, {\dashv} \}) \to Q \times \{ +1, -1 \}$; for each $q \in Q$, if a transition at the left end-marker $\delta(q, \vdash)$ is defined, then $\delta(q, \vdash) = (r, +1)$ for some $r \in Q$, and if a transition at the right end-marker $\delta(q, \dashv)$ is defined, then $\delta(q, \dashv) = (r, -1)$ for some $r \in Q$;
        \item the set of accepting states $F \subseteq Q$ effective at the right end-marker ($\dashv$).
    \end{itemize}
    A computation of a 2DFA on a string $s = a_1a_2 \ldots a_k$ is the longest sequence of configurations $(q_0, i_0)$, $(q_1, i_1)$, \ldots, $(q_\ell, i_\ell)$, \ldots in which $q_j \in Q$ and $i_j \in \{ 0, \ldots, k + 1 \}$ for each $j$ and also $i_0 = 0$. Let $a_0 = {\vdash}$ and $a_{k + 1} = {\dashv}$. For each $j \geqslant 1$, if $\delta(q_{j - 1}, a_{i_{j - 1}}) = (r, d)$, then $q_j = r$ and $i_j = i_{j - 1} + d$. If the transition $\delta(q_{j - 1}, a_{i_{j - 1}})$ is not defined, then the computation ends in the configuration $(q_{j - 1}, i_{j - 1})$.

    A string is accepted by a 2DFA, if the computation on it does not loop and ends in an accepting state at the right end-marker, that is, in a configuration $(q, k + 1)$ for $q \in F$.
\end{definition}

A model of direction-determinate 2DFA is also considered. These are such automata which can come in any of their states moving their head only in the fixed for this state direction. The concept of direction determinate automata was first defined by Kunc and Okhotin~\cite{KuncOkhotin_reversible_graphwalking}.
\begin{definition}[Kunc and Okhotin~\cite{KuncOkhotin_reversible_graphwalking}]
    A 2DFA $\mathcal{A} = (\Sigma, Q, q_0, \delta, F)$ is called direction-determinate, if there exists a fully defined function $d \colon Q \to \{ -1, +1 \}$, and for each $a \in \Sigma \cup \{ \vdash, \dashv \}$ and $q \in Q$, if the value $\delta(q, a)$ if defined and equal to $(r, d)$, then $d = d(r)$. The transition function of a direction-determinate automaton can be denoted as $\delta_a \colon Q \to Q$ for each symbol $a \in \Sigma \cup \{ {\vdash}, {\dashv} \}$, and an omitted direction of head moving is then defined by the function $d$ of the state in which the 2DFA just has come.
    
    The set of states of any direction-determinate 2DFA can be split into two disjoint subsets, $Q = Q_{+1} \cup Q_{-1}$ for $Q_{+1} = \set{q \in Q}{d(q) = +1}$ and $Q_{-1} = \set{q \in Q}{d(q) = -1}$.
\end{definition}

The concept of reversibility can be generalized to two-way automata. It was done in the paper by Kondacs and Watrous~\cite{KondacsWatrous}, in which it was also shown that two-way reversible automata recognize the same languages as 2DFA.
\begin{definition}[Kondacs and Watrous~\cite{KondacsWatrous}]
    A two-way reversible automaton (2RFA) is a direction-determinate 2DFA $(\Sigma, Q, q_0, \delta, F)$ in which $q_0$ is in the set $Q_{+1}$ and any two transitions by the same symbol from different states lead to distinct ones. That is, for each $a \in \Sigma \cup \{ {\vdash}, {\dashv} \}$, the function $\delta_a$ is injective, and if $\delta(p, a) = \delta(p', a) = (q, d(q))$, then $p$ and $p'$ are the same.
\end{definition}

In this work, it is essential to define an intermediate model between one-way and two-way automata. It is a model of automata which changes a direction of reading a string only at the end-markers.
\begin{definition}
    A sweeping deterministic automaton (sDFA) is a direction determinate 2DFA $(\Sigma, Q, q_0, \delta, F)$ in which, for every $a \in \Sigma$, if $q \in Q_{+1}$, then $\delta_a(q) \in Q_{+1}$, and, similarly, if $q \in Q_{-1}$, then $\delta_a(q) \in Q_{-1}$.
\end{definition}

A model of sweeping reversible automata can be defined in the same way.
\begin{definition}
    A sweeping reversible automaton (sRFA) is an sDFA which has injective transition function $\delta_a$ for each $a \in \Sigma \cup \{ {\vdash}, {\dashv} \}$.
\end{definition}

Results obtained in this work are connected with the transformation of MRFA to 2RFA. First, an upper bound is obtained for the case of an arbitrary alphabet, and then is improved for a unary alphabet.

\section{Upper bound on the MRFA to 2RFA transformation}\label{section:upper-bound}
The following result about the MRFA to 2RFA transformation is based on methods investigated by Kondacs and Watrous~\cite{KondacsWatrous}, by which they demonstrated a simulation of classic one-way deterministic automata (1DFA) by 2RFA. The construction by Kondacs and Watrous~\cite{KondacsWatrous} can be applied to one-way reversible automata with multiple initial states, and its modification is that a 2RFA must iterate over all initial states of the given automaton and check if an input string is accepted from any of them.
\begin{theorem}\label{theorem:MRFA-to-2RFA-upper-bound-arbitrary-alphabet}
    Every MRFA with $n$ states can be transformed to a 2RFA with $2n$ states.
\end{theorem}
\begin{proof}
    For the given MRFA $\mathcal{A} = (\Sigma, P, P_0, \gamma, E)$, let all its initial states be enumerated as $P_0 = \{ p_0^1, p_0^2, \ldots, p_0^k \}$. Then, a direction-determinate 2DFA $\mathcal{B} = (\Sigma, Q, q_0, \delta, F)$ is constructed and proved to be reversible. In the automaton $\mathcal{B}$,
    \begin{itemize}
        \item the set of states is $Q = P \times \{ -1, +1 \}$;
        \item the initial state is $q_0 = (p_0^1, +1)$;
        \item the direction for each state $(p, i) \in Q$ is defined as $d((p, i)) = i$, that is, the set $Q$ is split into $Q_{+1} = P \times \{ +1 \}$ and $Q_{-1} = P \times \{ -1 \}$;
        \item the transition function $\delta_a$ by each symbol $a \in \Sigma$ is defined in the following way:
        \begin{align*}
            \delta_a((p, +1)) &=
            \begin{cases}
                (\gamma_a(p), +1), &\text{if the value } \gamma_a(p) \text{ is defined},\\
                (p, -1), &\text{otherwise};\\
            \end{cases}
            \\
            \delta_a((p, -1)) &= 
            \begin{cases}
                (\gamma_a^{-1}(p), -1), &\text{if the value } \gamma_a^{-1}(p) \text{ is defined},
                \\
                \text{undefined}, &\text{otherwise};
            \end{cases}
        \end{align*}
        \item the transition functions $\delta_{\vdash}$ and $\delta_{\dashv}$ by the end-markers are defined as
        \begin{align*}
            \delta_{\vdash}(q_0) &= (p_0^1, +1),
            \\
            \delta_{\vdash}((p_0^j, -1)) &= (p_0^{j + 1}, +1), &&(1 \leqslant j \leqslant k - 1),
            \\ 
            \delta_{\dashv}((p, +1)) &= (p, -1), &&(p \notin E);
        \end{align*}
        \item the set of accepting states is $F = \set{(p, +1)}{p \in E}$.
    \end{itemize}

    Next, the constructed direction-determinate automaton is proved to be reversible. It is left to understand that the transition functions $\delta_a$ are injective for each $a \in \Sigma \cup \{ {\vdash}, {\dashv} \}$. For each state $(p, i)$, it is proved that there is at most one transition in 2DFA by which the automaton comes to the state for each alphabet symbol.
    \begin{itemize}
        \item Let $a = {\vdash}$. By transitions at the left end-marker, the automaton comes only to states of a form $(p_0^j, +1)$ for $j \in \{ 1, \ldots, k \}$; and the previous state can be reconstructed uniquely. Indeed, it is possible to come in $(p_0^1, +1)$ after a turn at the left end-marker only from the state $(p_0^1, +1)$, and the automaton comes to $(p_0^j, +1)$ only from the state $(p_0^{j - 1}, -1)$ for every $j$, where $2 \leqslant j \leqslant k$.
        \item Let $a = {\dashv}$. Then the transition at the right end-marker to the state $(p, i)$ is possible only if $i = -1$, and it can be defined only for the state $(p, +1)$.
        \item Let $a \in \Sigma$, and $i = +1$. Then the transition by $a$ to the state $(p, +1)$ can be defined only for the state $(\gamma_a^{-1}(p), +1)$, if $\gamma_a^{-1}(p)$ is defined.
        \item Let $a \in \Sigma$, and $i = -1$. Potentially, there are two transitions by $a$ to the state $(p, -1)$: one is from $(\gamma_a(p), -1)$, and other is from $(p, +1)$. The first one is possible only if the value $\gamma_a(p)$ is defined, and the second one takes place only in the case of value $\gamma_a(p)$ is not defined. Therefore, the state preceding $(p, -1)$ can be restored uniquely.
    \end{itemize}

    Now, the constructed 2RFA $\mathcal{B}$ is shown to recognize the same language as the given MRFA $\mathcal{A}$. It can be done by proving the next claim by induction.
    \begin{claim}
        A string $s$ is accepted by the MRFA $\mathcal{A}$ from an initial state $p_0^j$ in the computation $p_0^j$, $p_1$, $p_2$, \ldots, $p_{|s|}$ and is rejected in the computations from each initial state  $p_0^{j'}$ for $1 \leqslant j' < j$ if and only if the 2RFA $\mathcal{B}$ in its computation on $s$ 
        visits all the configurations $((p_0^{j'}, +1), 1)$ for $j' \in \{ 1, \ldots, j - 1 \}$ one by one and accepts $s$ at the right end-marker after left-to-right pass in the configurations $((p_0^j, +1), 1)$, $((p_1, +1), 2)$, \ldots, $((p_{|s|}, +1), |s| + 1)$.
    \end{claim}
\end{proof}

For the case of unary automata, the upper bound of $2n$ can be improved. First, necessary definitions are introduced and auxiliary lemmata are proved.

As an MRFA's transition function is injective, all states of the automaton can be split into disjoint cycles and tails.
\begin{definition}
    A cycle in a unary MRFA is a set of states $q_1$, $q_2$, \ldots, $q_k$ such that the transition $\delta_a(q_i) = q_{(i \bmod k) + 1}$ is defined for every $i \in \{ 1, \ldots, k \}$. There $\delta_a$ is the transition function of the MRFA by the unique symbol from the alphabet. The length of a cycle is its number of states.
\end{definition}
\begin{definition}
    A tail in a unary MRFA is a set of states $q_1$, $q_2$, \ldots, $q_k$ in which there is a transition $\delta_a(q_i) = q_{i + 1}$ for each $i \in \{ 1, \ldots, k - 1 \}$, but the values $\delta_a(q_k)$ and $\delta_a^{-1}(q_1)$ are undefined. There $\delta_a$ is the transition function of the MRFA by its unique symbol. The length of a tail is the number of its states, the first and the last tail's states are $q_1$ and $q_k$ correspondingly.
\end{definition}

The next lemma states that every unary MRFA can be transformed to the following form: all its states are split into cycles of different lengths and one tail, and there is a single initial state in every cycle and in the tail.
\begin{lemma}\label{lemma:MRFA-form}
    Any unary MRFA $\mathcal{A}$ can be transformed to a unary MRFA $\mathcal{A}'$ recognizing the same language such that
    \begin{itemize}
        \item $\mathcal{A}'$ has at most $\mathcal{A}$'s number of states,
        \item all states of $\mathcal{A}'$ are split into several cycles of pairwise lengths and one tail,
        \item every cycle and the tail in $\mathcal{A}'$ have exactly one initial state,
        \item the first tail's state is initial, and the last one is accepting.
    \end{itemize}
\end{lemma}
\begin{proof}
    Let an arbitrary state $q$ of $\mathcal{A}$ be fixed, and then transitions by the unique symbol $a$ made by the automaton in its computation starting in $q$ are considered. As the automaton is reversible, there are two cases: either $\mathcal{A}$ loops in $q$ or it comes to a state $p$ with an undefined transition by $a$. In the first case, states visited by the automaton form a cycle, and in the second case, they are a part of a tail. Thus, to distinguish all tails, it is sufficient to iterate through all the MRFA's states without ingoing transitions and mark all reachable from them states as tails. All the remaining states can be split into cycles, because each of them has ingoing and outgoing transitions by $a$.

    To ensure that the properties for tails and cycles hold, first remove all cycles of $\mathcal{A}$ containing no initial states. Since these cycles are unreachable by any input string, the automaton recognizes the same language without them. Now fix a number $\ell$ and consider all cycles of length $\ell$. In each of these cycles, the automaton $\mathcal{A}$ accepts precisely the strings with lengths of certain residuals modulo $\ell$. Thus, all these cycles can be replaced by a single cycle of length $\ell$ with one initial state, and with accepting states corresponding to the accepted residuals modulo $\ell$. Finally, consider the tails. In its tails, the automaton recognizes a finite language, so this language can be represented by a single tail leading from an initial state to an accepting state.
\end{proof}

The definition of cycles' and a tail's lengths is introduced, as well as the definition of the number of accepting and rejecting states in each cycle.
\begin{definition}
    Let a unary MRFA be of the form from Lemma~\ref{lemma:MRFA-form} and have $k$ cycles enumerated from 1 to $k$ and one tail. Then the values $\text{rej}_i$ and $\text{acc}_i$ are the numbers of rejecting and accepting states correspondingly in the $i$-th cycle for each $i \in \{ 1, \ldots, k \}$. The value $\text{len}_i$ is the length of $i$-th cycle for each $i \in \{ 1, \ldots, k \}$, and $\text{len}_{k + 1}$ is the length of the tail.
\end{definition}

\begin{figure}[t!]
    \hspace{-30mm}
    \begin{minipage}[h!]{0.325\linewidth}
        \center{\includegraphics[scale=0.3]{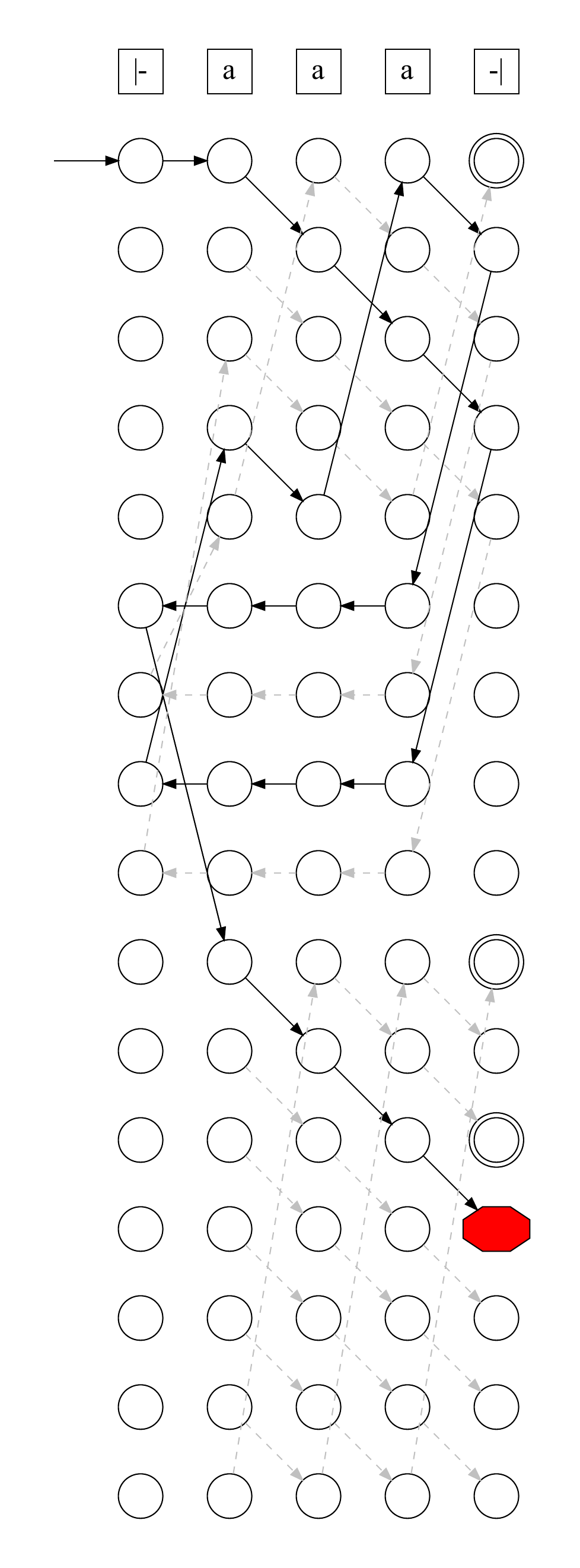}}
    \end{minipage}
    \hfill
    \hspace{-20mm}
    \begin{minipage}[h!]{0.325\linewidth}
        \center{\includegraphics[scale=0.3]{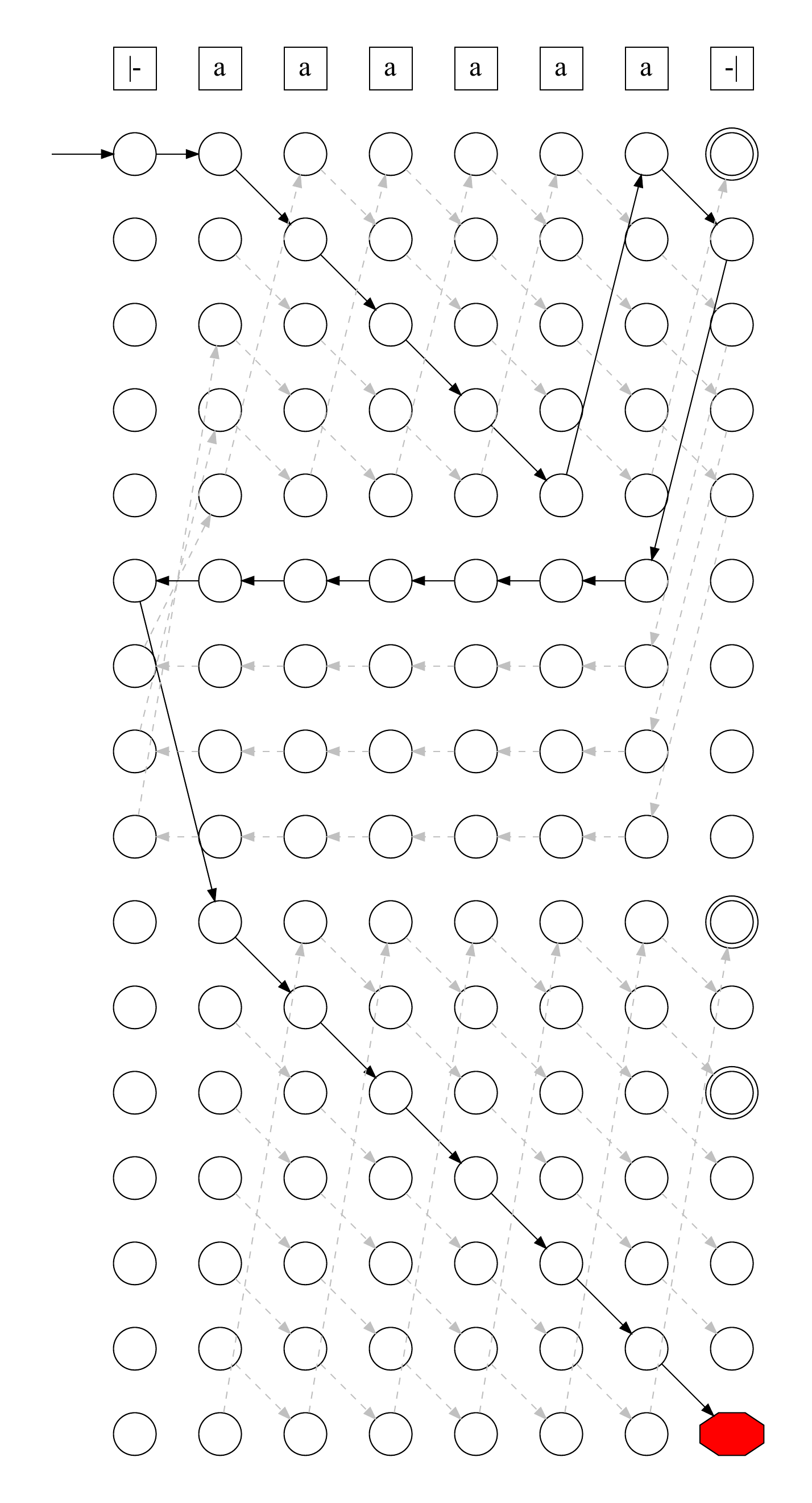}}
    \end{minipage}
    \hfill
    \begin{minipage}[h!]{0.325\linewidth}
        \center{\includegraphics[scale=0.3]{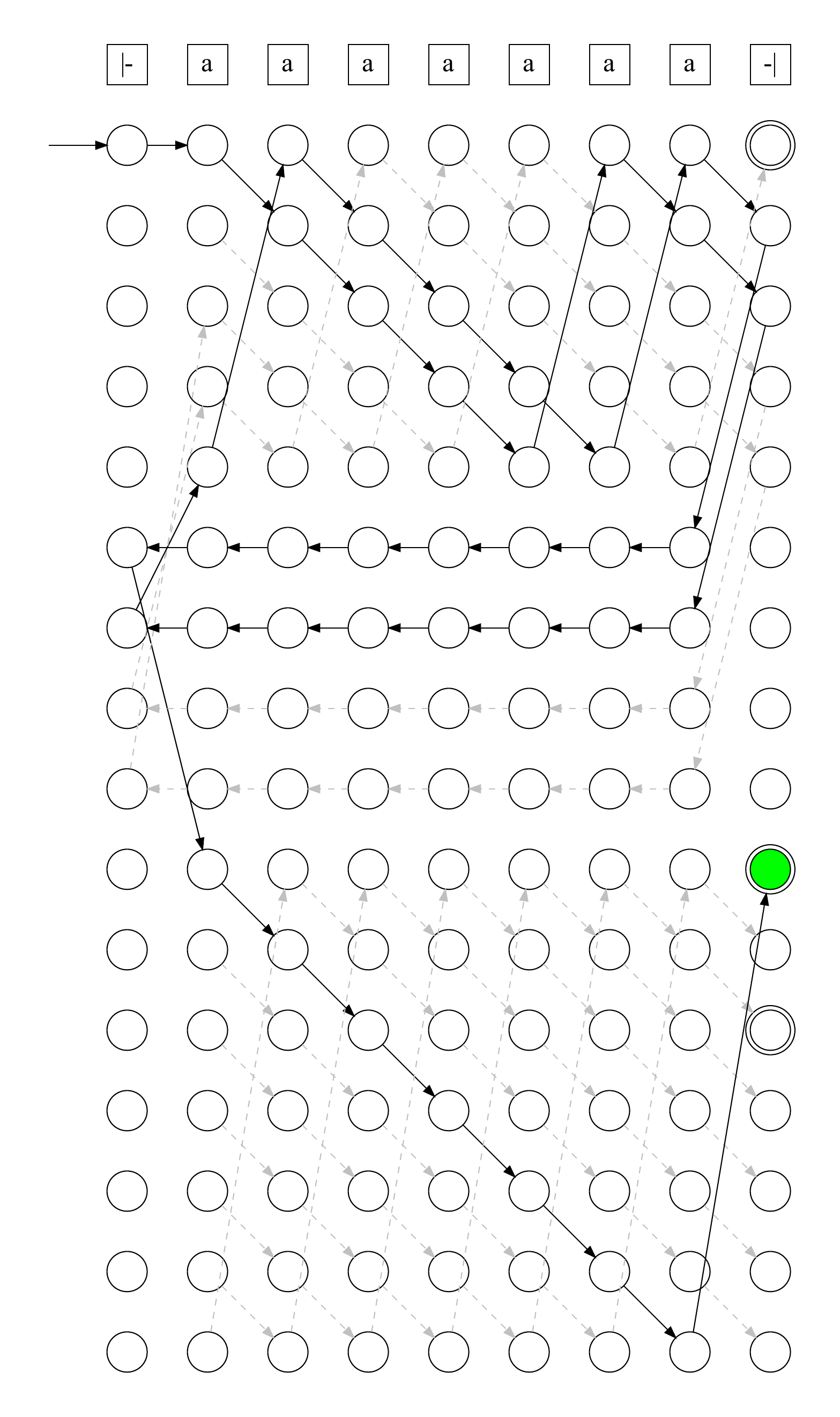}}
    \end{minipage}
    \hspace{+10mm}
    \caption{Computations of the constructed sRFA recognizing the language $(a^5)^* \cup (a^7)^* \cup aa(a^7)^*$.}
    \label{fig:constructed-unary-sRFA-computations}
\end{figure}

In the following lemma, a new transformation of unary MRFA without undefined transitions to unary sRFA is investigated. A sweeping automaton reads input strings in the same cycles as an MRFA, and processes strings rejected in a cycle in additional states. An example of computations of the sRFA for an MRFA with two cycles with five and seven states recognizing the language $(a^5)^* \cup (a^7)^* \cup aa(a^7)^*$ is given in Figure~\ref{fig:constructed-unary-sRFA-computations}.

\begin{lemma}\label{lemma:unary-MPerFA-to-sRFA-upper-bound}
    Any unary MRFA of the form from Lemma~\ref{lemma:MRFA-form} with $n$ states split into $k$ cycles can be transformed to an sRFA with $n + \sum_1^k\text{rej}_i - \max_{1 \leqslant i \leqslant k} \text{rej}_i$ states.
\end{lemma}
\begin{proof}
    Fix a partition of the set of states $Q$ of the given MRFA $(\{ a \}, Q, Q_0, \delta, F)$ to $k$ cycles of lengths $\ell_1$, $\ell_2$, \ldots, $\ell_k$:
    \begin{align*}
        Q &= \bigcup\limits_{i = 1}^k \{ q_i^0, q_i^1, \ldots, q_i^{\ell_i - 1}\},
        \intertext{
            whereas
        }%
        Q_0 &= \{ q_1^0, q_2^0, \ldots, q_k^0 \}.
    \end{align*}
    Denote by $f_i$ the number of the first rejecting state in the $i$-th cycle. That is, $q_i^{f_i} \notin F$ and $q_i^j$ is accepting in the MRFA for each $j < f_i$. Without loss of generality, assume that the value $\max_i \{ \text{rej}_i\}$ is equal to $\text{rej}_k$. Now, an sRFA $(\{ a \}, Q', q_0, \delta', F)$ is constructed with the set of states defined as
    \begin{equation*}
        Q' = Q \cup \bigcup\limits_{i = 1}^{k - 1} \set{r_i^j}{ 0 \leqslant j < \ell_i, \; q_i^j \notin F},
    \end{equation*}
    where each state from $Q$ can be reached only by a left-to-right transition, and every state from $Q' \setminus Q$ can be entered only by a right-to-left transition. That is, the set $Q'$ is split into $Q'_{+1} = Q$ and $Q'_{-1} = Q' \setminus Q$. The set of accepting states of the sRFA coincides with the MRFA's set of accepting states, and the initial state is defined as $q_0 = q_1^0$.

    The transition function $\delta'$ is further defined. The states from $Q$ form the same cycles by $a$ in the sRFA and in the MRFA:
    \begin{align*}
        \delta_a'(q_i^j) &= q_i^{(j + 1) \bmod \ell_i},
        \intertext{
        and there are loops by $a$ in states $r_i^j$,
        }%
        \delta_a'(r_i^j) &= r_i^j.
        \intertext{
        The sRFA turns at the right end-marker in rejecting states of the MRFA coming in states $r_i^j$,
        }%
        \delta_{\dashv}'(q_i^j) &= r_i^j && (q_i^j \notin F, \; 1 \leqslant i < k).
        \intertext{
        At the left end-marker, the sRFA does not leave its initial state $q_1^0$,
        }%
        \delta'_{\vdash}(q_1^0) &= q_1^0.
        \intertext{
        In each cycle with the number $i \leqslant k - 1$, there is a transition at the left end-marker from a state $r_i^{f_i}$ to the MRFA's initial state from the next cycle. In states $r_i^j$ for $j \neq f_i$, the sRFA's purpose is to make a turn at the left end-marker and then to finish in the state $q_i^{f_i}$ after the left-to-right pass in the $i$-th cycle:
        }
        \delta_{\vdash}'(r_i^{f_i}) &= q_{i + 1}^0 && (1 \leqslant i < k), \\
        \delta_{\vdash}'(r_i^j) &= q_i^{f_i - j + \ell_i}, && (j \neq f_i, \; 1 \leqslant i < k).
    \end{align*}

    Next, the correctness of the transformation is proved, that is, all transitions are indeed reversible.
    \begin{claim}
        The transition functions $\delta'_{\vdash}$ and $\delta'_{\dashv}$ are injective.
    \end{claim}
    \begin{proof}
        First, the transition function at the left end-marker $\delta'_{\vdash}$ is proved to be injective. Let a transition at the left end-marker lead to some state $q_i^j$. If $q_i^j = q_1^0$, then the only possible transition at the left end-marker to this state is from this state itself. Indeed, the state $q_1^0$ belongs to the first cycle, so if there is a transition at the left end-marker to it defined for some state $r_{i'}^{j'}$, then $i' = 1$ and $j' \neq f_1$. The transition at the left end-marker maps the state $r_1^{j'}$ to the state $q_1^{f_1 - j' + \ell_1}$, and if this state is equal to $q_1^0$, then $f_1 + \ell_1 = j'$. The sum on the left is always at least $\ell_1$, whereas $j' < \ell_1$, a contradiction. Now consider the case where $q_i^j \neq q_1^0$. If $j \neq 0$, then the definition of the transition function uniquely determines the state which is mapped by a transition at the left end-marker to $q_i^j$. Namely, this is the state $r_i^{f_i - j + \ell_i}$. If $j = 0$, then a transition to $q_i^0$ for $i > 1$ is possible only from the state $r_{i - 1}^{f_{i - 1}}$.

        Now, the transitions at the right end-marker ${\dashv}$ are proved to be reversible. At ${\dashv}$, the automaton only comes from states $q_i^j$ to states $r_i^j$, so the state from which the transition is made can be restored uniquely.
    \end{proof}

    It is left to prove reversibility of the transitions by the symbol $a$.
    \begin{claim}
        The transition function $\delta'_a$ is injective.
    \end{claim}
    \begin{proof}
        By the definition of the transition function, a state $r_i^j$ can be reached by $a$ only from itself. And there is only one transition by $a$ to $q_i^j$, and it is defined for $q_i^{(j - 1 + \ell_i) \bmod \ell_i}$.
    \end{proof}

    Next, the sRFA is proved to recognize the same language as the MRFA.
    \begin{claim}
        The MRFA accepts a string $s$ from an initial state $q_j^0$ and rejects it from each initial state $q_{j'}^0$ for $1 \leqslant j' < j$ if and only if the sRFA visits all the configurations $(q_{j'}^0, 1)$ for $1 \leqslant j' < j$ one by one, and accepts the string $s$ at the right end-marker after the left-to-right pass in configurations $(q_j^0, 1)$, $(q_j^1, 2)$, \ldots, $(q_j^{|s| \bmod \ell}, |s| + 1)$.
    \end{claim}
    \begin{proof}
        The sRFA checks every $i$-th cycle of the MRFA one by one in a computation on an input string $s$ starting at the first symbol of $s$ in the state $q_i^0$. The sRFA immediately accepts the input string if it comes to an accepting state $q_i^j \in F$ at the right end-marker, because $s$ is in the MRFA's language in this case. And if the sRFA comes to a state $q_i^{j'} \notin F$ for $j' \neq f_i$ at the right end-marker, then it loops in the state $r_i^{j'}$ during the right-to-left pass first, and then comes to the state $q_i^{f_i - j' + \ell_i}$ after turning at the left end-marker. And, finally, the sRFA reads $s$ in the $i$-th cycle from left to right once again this time coming in the state $q_i^{f_i}$ at the right end-marker. Then, after a turn at the right end-marker, the sRFA comes to $r_i^{f_i}$, reads the input string from right to left and comes to the state $q_{i + 1}^0$ after the transition at the left end-marker. Thus, the sRFA iterates over all the MRFA's cycles one by one while finding the first cycle in which the string is accepted. If there are no such cycles, then the string $s$ is not from the language, and the sRFA rejects it at the right end-marker in the last $k$-th cycle.
    \end{proof}

    Now, the sRFA's states are counted. Their number is equal to the size of $Q$ plus the total number of rejecting states in all cycles with numbers $i < k$. This is equal to $n + \sum_i^{k - 1}\text{rej}_i$ or to $n + \sum_i^k\text{rej}_i - \max_{1 \leqslant i \leqslant k} \{ \text{rej}_i \}$.
\end{proof}

The next lemma is provided for arbitrary unary MRFA, which may have undefined transitions. This time, these automata are transformed to 2RFA rather than to sRFA. It is necessary to preserve the state complexity's asymptotics for the transformation.
\begin{lemma}\label{lemma:unary-MRFA-to-unary-2RFA-upper-bound}
    Any unary MRFA with states split into $k$ cycles and a tail can be transformed to 2RFA with
    \begin{equation*}
        n + \sum\limits_{i = 1}^k \text{rej}_i + \text{len}_{k + 1} - \max \left( \set{\text{rej}_i}{1 \leqslant i \leqslant k} \cup \{ \text{len}_{k + 1} \} \right)
    \end{equation*}
    states.
\end{lemma}
\begin{proof}
    Let all cycles and the tail be enumerated in ascending order of their lengths $\text{len}_i$. The automaton similar to the sRFA from Lemma~\ref{lemma:unary-MPerFA-to-sRFA-upper-bound} is constructed, but this time it also processes the tail $\{ q_t^0, \ldots, q_t^{\ell_t - 1} \}$, where $t$ is its number and $\ell_t = \text{len}_t$ is its length. For this, the 2RFA has the MRFA's tail's states, and states $r_t^i$ for $i \in \{ 0, \ldots, \ell_t - 1 \}$ for reading the string from right to left and then proceeding to the next cycle in the case of rejecting the string in the tail. The 2RFA's transitions for simulating the MRFA's behaviour in the tail are defined as follows. In a configuration $(q_t^0, 1)$, the 2RFA reads the string from left to right in states $q_t^i$,
    \begin{align*}
        \delta'_a(q_t^i) &= q_t^{i + 1}, && (0 \leqslant i \leqslant \ell_t - 1).
        \\
        \intertext{%
            If the input string has the length at least $\ell_t$, then the MRFA cannot accept it in its tail. Therefore, the 2RFA visits the configuration $(q_t^{\ell_t - 1}, \ell_t)$ and then comes to the state $r_t^{\ell_t - 1}$ moving its head to the left to proceed to the next MRFA's cycle afterwards,
        }%
        \delta'_a(q_t^{\ell_t - 1}) &= r_t^{\ell_t - 1}.
        \\
        \intertext{%
            If the string $s$ has the length at most $\ell_t - 1$, then the 2RFA comes to the configuration $(q_i^{|s|}, |s| + 1)$ after reading $s$ from left to right. If the state $q_i^{|s|}$ is accepting in the MRFA, then the 2RFA also accepts. Otherwise, the 2RFA turns at the right end-marker and comes to the state $r_t^{|s|}$ to proceed a simulation of the next MRFA's cycle after reading the string from right to left:
        }%
        \delta'_{\dashv}(q_t^i) &= r_t^i, && (0 \leqslant i \leqslant \ell_t - 1, \; q_t^i \notin F).
        \\
        \intertext{%
            In states $r_t^i$, the 2RFA reads the string from right to left decreasing the counter $i$ until reaching the configuration $(r_t^0, 0)$,
        }%
        \delta'_a(r_t^i) &= r_t^{i - 1}.
        \\
        \intertext{%
            From the configuration $(r_t^0, 0)$, the 2RFA turns at the right end-marker and comes to the initial state $q_{t + 1}^0$ of the next MRFA's cycle,
        }%
        \delta'_{\vdash}(r_t^0) &= q_{t + 1}^0.
    \end{align*}

    The key difference between processing a tail and processing a cycle is that the 2RFA does not loop in one state $r_t^i$ while reading the string from right to left after an unsuccessful attempt during the tail's simulation. Instead, the automaton visits states $r_t^i$ decreasing the index $i$ until it reaches $r_t^0$. After a turn at the left end-marker in $r_t^0$, the 2RFA enters the state $q_{t + 1}^0$ of the next MRFA's cycle. It is also worth noting that if the tail is last in the order of the simulation, that is, $t = k + 1$, where $k$ is the number of the MRFA's cycles, then there are no states $r_t^i$ defined, because the 2RFA can immediately reject in a state from the tail upon reaching the right end-marker. Moreover, if the tail is last, then the resulting two-way reversible automaton is a sweeping reversible automaton (sRFA).
\end{proof}

An upper bound on the transformation of unary MRFA to unary 2RFA recognizing the same language is obtained in the next theorem. It is lower than the upper bound of $2n$ obtained for an arbitrary alphabet in Theorem~\ref{theorem:MRFA-to-2RFA-upper-bound-arbitrary-alphabet}.
\begin{theorem}
    For any unary MRFA with $n$ states, there exists a unary 2RFA with at most $2(n + 1) - \sqrt{6(n + 1)} + \frac{3}{2}$ states recognizing the same language.
\end{theorem}
\begin{proof}
    Assume that the given MRFA is already in the form described in Lemma~\ref{lemma:MRFA-form}: its states are partitioned into $k$ cycles and at most one tail. If the MRFA has no tail, then define $\text{len}_{k + 1} = 0$. Let $\max_{1 \leqslant i \leqslant k + 1} \text{len}_i = m$. Consider the 2RFA constructed in Lemma~\ref{lemma:unary-MRFA-to-unary-2RFA-upper-bound}. Its number of states is
    \begin{equation}\label{eq:number-of-2RFA-states}
        n + \sum\limits_{i = 1}^k\text{rej}_i + \text{len}_{k + 1} - \max \left( \set{\text{rej}_i}{1 \leqslant i \leqslant k} \cup \{ \text{len}_{k + 1} \} \right).
    \end{equation}
    To obtain an upper bound on this expression, the following auxiliary claim is needed.
    \begin{claim}\label{claim:sum-minus-max-upper-bound}
        Let $(s_i)_{i = 1}^n$ be a sequence of integer numbers, and $s_i \leqslant t_i$ for all $i$. Then
        \begin{equation*}
            \sum\limits_{i = 1}^n s_i - \max(\set{s_i}{1 \leqslant i \leqslant n}) \leqslant \sum\limits_{i = 1}^n t_i - \max(\set{t_i}{1 \leqslant i \leqslant n}).
        \end{equation*}
    \end{claim}
    \begin{proof}
        Let the set $\set{s_i}{1 \leqslant i \leqslant n}$ have $s_j$ as the maximal element, and 
        the maximal element in the set $\set{t_i}{1 \leqslant i \leqslant n}$ is $t_k$. Then, it is possible to write
        \begin{align*}
            \sum\limits_{i = 1}^n s_i - \max(\set{s_i}{1 \leqslant i \leqslant n}) &= s_k + \sum\limits_{i \not\in \{ j, k \}} s_i,
            \\
            \sum\limits_{i = 1}^n t_i - \max(\set{t_i}{1 \leqslant i \leqslant n}) &= t_j + \sum\limits_{i \not\in \{ j, k \}} t_i.
        \end{align*}
        Since $\sum\limits_{i \not\in \{ j, k \}} s_i \leqslant \sum\limits_{i \not\in \{ j, k \}} t_i$, it suffices to show that $s_k \leqslant t_j$ to prove the inequality. Indeed, since $s_j$ is the maximum, it is true that $s_k \leqslant s_j$, while $s_j \leqslant t_j$ also holds. Hence, $s_k \leqslant s_j \leqslant t_j$, that is, $s_k \leqslant t_j$.
    \end{proof}
    
    It can be assumed that each cycle and the tail of the given MRFA contain at least one accepting state; otherwise, cycles and the tail without accepting states could be removed without changing the set of strings accepted by the MRFA. Thus, it can be assumed that $\text{rej}_i \leqslant \text{len}_i - 1$, and by Claim~\ref{claim:sum-minus-max-upper-bound}, the number of states in the 2RFA can be bounded by substituting $\text{len}_i - 1$ for $\text{rej}_i$ in the expression~\eqref{eq:number-of-2RFA-states}:
    \begin{multline*}
        \sum\limits_{i = 1}^k \text{rej}_i + \text{len}_{k + 1} - \max \left( \set{\text{rej}_i}{1 \leqslant i \leqslant k} \cup \{ \text{len}_{k + 1} \} \right)
            \leqslant \\ \leqslant
        \overbrace{\sum\limits_{i = 1}^k \left( \text{len}_i - 1 \right) + \text{len}_{k + 1}}^{= n - k} - \overbrace{\max \left( \set{\text{len}_i - 1}{1 \leqslant i \leqslant k} \cup \{ \text{len}_{k + 1} \} \right)}^{\geqslant m - 1}
            \leqslant \\ \leqslant
        n - k - m + 1.
    \end{multline*}
    Thus, an upper bound on the number of the 2RFA's states is obtained:
    \begin{equation*}
        n + \sum\limits_{i = 1}^k \text{rej}_i + \text{len}_{k + 1} - \max \left( \set{\text{rej}_i}{1 \leqslant i \leqslant k} \cup \{ \text{len}_{k + 1} \} \right) \leqslant 2n - k - m + 1.
    \end{equation*}
    To eliminate the variable $m$, a lower bound on it in terms of $n$ and $k$ is derived. Since all cycles in the MRFA have pairwise distinct lengths, it is true that $m \geqslant k$, and the number of states of the MRFA can be bounded as follows:
    \begin{equation*}
        n = \sum\limits_{1 \leqslant i \leqslant k} \text{len}_i + \text{len}_{k + 1} \leqslant m + (m - 1) + \ldots + (m - k + 1) + m.
    \end{equation*}
    Next, the expression on the right can be rewritten:
    \begin{multline*}
        n \leqslant m + (m - 1) + \ldots + (m - k + 1) + m
            = \\ =
        \frac{m(m + 1)}{2} - \frac{(m - k)(m - k + 1)}{2} + m
            = \\ =
        \frac{m^2 + m - m^2 + 2mk - m - k^2 + k}{2} + m
            = \\ =
        mk - \frac{k^2 - k}{2} + m = m(k + 1) - \frac{(k + 1)k}{2} + k.
    \end{multline*}
    Dividing both sides of the inequality by $k + 1$ yields
    \begin{equation*}
        n \leqslant m(k + 1) - \frac{(k + 1)k}{2} + k.
    \end{equation*}
    \begin{equation*}
        \frac{n}{k + 1} \leqslant m - \frac{k}{2} + \left(1 - \frac{1}{k + 1}\right).
    \end{equation*}
    \begin{equation*}
        \frac{n + 1}{k + 1} + \frac{k}{2} - 1 \leqslant m.
    \end{equation*}
    Then, this inequality is applied to the upper bound on the number of states of the 2RFA:
    \begin{equation*}
        2n - k - m + 1 \leqslant 2n - k - \frac{n + 1}{k + 1} - \frac{k}{2} + 1 + 1 = 2n + 2 - \left( \frac{n + 1}{k + 1} + \frac{3}{2}k \right).
    \end{equation*}
    It remains to eliminate the variable $k$. To this end, a lower bound on the expression $\frac{n + 1}{k + 1} + \frac{3}{2}k$ is needed, which requires differentiating with respect to $k$ to find the minimum:
    \begin{equation*}
        \left( \frac{n + 1}{k + 1} + \frac{3}{2}k \right)'_k = -\frac{n + 1}{(k + 1)^2} + \frac{3}{2}.
    \end{equation*}
    It follows that the expression $\frac{n + 1}{k + 1} + \frac{3}{2}k$ increases if and only if $-\frac{n + 1}{(k + 1)^2} + \frac{3}{2} > 0$ or $(k + 1)^2 > \frac{2}{3}(n + 1)$. Hence, the minimum of the expression is attained at $k + 1 = \sqrt{\frac{2(n + 1)}{3}}$. This yields an upper bound on the number of states of the 2RFA that depends only on $n$:
    \begin{multline*}
        2n - k - m + 1 \leqslant 2n + 2 - \left( \frac{n + 1}{k + 1} + \frac{3}{2}k \right)
            \leqslant \\ \leqslant
        2n + 2 - \left( (n + 1) \sqrt{\frac{3}{2(n + 1)}} + \frac{3}{2}\sqrt{\frac{2(n + 1)}{3}} - \frac{3}{2} \right) 
            = \\ =
        2n + 2 - \sqrt{n + 1}\overbrace{\left( \sqrt{\frac{3}{2}} + \frac{3}{2}\sqrt{\frac{2}{3}}\right)}^{= \sqrt{\frac{3}{2}} + \sqrt{\frac{3}{2}} = \sqrt{6}} + \frac{3}{2} = 2(n + 1) - \sqrt{6(n + 1)} + \frac{3}{2}.
    \end{multline*}
    The desired upper bound on the state complexity of transforming MRFA to 2RFA over a one-symbol alphabet is proved.
\end{proof}

Now, to prove a lower bound on the state complexity of transforming MRFA to 2RFA, an auxiliary result on transforming 2RFA to sDFA is needed.

\section{Transformation of 2RFA to sDFA}\label{section:2RFA-to-sDFA-transformation}
Kunc and Okhotin~\cite{KuncOkhotin_unary_2DFA_to_sDFA,KuncOkhotin_2DFA_to_sDFA} define 2DFA with acceptance at both end-markers. All statements from these papers on which the proof of the result in this section relies were established for this model.
\begin{definition}[Kunc and Okhotin~\cite{KuncOkhotin_unary_2DFA_to_sDFA,KuncOkhotin_2DFA_to_sDFA}]
    A 2DFA (with two-sided acceptance) is a quadruple $\mathcal{A} = (\Sigma, Q, q_1, \delta)$, in which $\Sigma$ is a finite alphabet with ${\vdash}, {\dashv} \notin \Sigma$, $Q$ is a finite set of states, $q_1 \in Q$ is the initial state and $\delta \colon Q \times (\Sigma \cup \{{\vdash}, {\dashv}\}) \to Q \times \{ -1, +1 \}$ is a partially defined transition function.

    A computation of $\mathcal{A}$ on a string $w = a_1 \ldots a_{\ell} \in (\Sigma \cup \{{\vdash}, {\dashv}\})^+$ beginning with a configuration $(p_0, i_0)$ is the longest sequence $(p_0, i_0)$, $(p_1, i_1)$, $\ldots$, finite or infinite, in which
    \begin{itemize}
        \item $p_t \in Q$ and $0 \leqslant i_t \leqslant \ell - 1$ for each $t$-th step, except maybe for the last element of a finite computation, which may have $i_t \in \{-1, \ell\}$;
        \item every next element $(p_t, i_t)$, if it is defined, satisfies $\delta(p_{t - 1}, a_{i_{t - 1}}) = (p_t, d_t)$ and $i_t = i_{t - 1} + d_t$.
    \end{itemize}
    The computation beginning with a given configuration $(p_0, i_0)$ is always uniquely defined. It is accepting if it is finite and its last configuration $(p_f , i_f)$ satisfies $i_f \in \{-1, \ell\}$. In this case, this last configuration is denoted by $\delta^*_w(p_0, i_0) = (p_f, i_f)$. Then $\mathcal{A}$ is said to accept an input string $w \in \Sigma^*$ if $\delta^*_{{\vdash} w {\dashv}}(q_1, 0)$ is defined. Define $L(\mathcal{A}) = \set{w}{\mathcal{A} \text{ accepts } w}$.
\end{definition}
In the definition given by Kunc and Okhotin~\cite{KuncOkhotin_unary_2DFA_to_sDFA,KuncOkhotin_2DFA_to_sDFA}, head positions on the input string $w = a_1 \ldots a_\ell$ are numbered starting from one, whereas in the definition above they are numbered starting from zero, consistently with the definition of classical 2DFA.

It is possible to define a reversible variant of 2DFA with two-sided acceptance as in the case of classical 2DFA.
\begin{definition}
    A 2RFA (with two-sided acceptance) is a 2DFA $(\Sigma, Q, q_1, \delta)$ with two-sided acceptance 
    \begin{itemize}
        \item which is direction determinate, that is, there exists a function $d \colon Q \to \{ -1, +1 \}$, and $\delta(q, a) = (p, d(p))$ for every $q, \in Q$ and $a \in \Sigma$,
        \item reversible, that is, $\delta(q, a) = \delta(p, a) = (r, d(r))$ implies $q = p$ for each $q, p \in Q$ and $a \in \Sigma$.
    \end{itemize}
\end{definition}

Classical 2DFA can be transformed to the model defined by Kunc and Okhotin with preserving the number of states. Furthermore, the transition functions of both automata work in the same way excluding the case, when a classical 2DFA accepts an input string at the right end-marker in an accepting state, while a 2DFA with two-sided acceptance makes a transition to the right in the same state. Thus, this transformation preserves reversibility.
\begin{claim}\label{claim:2DFA-to-two-side-acceptance-2DFA}
    For any 2DFA, there exists a 2DFA with two-sided acceptance with the same set of states recognizing the same language. If the given automaton is a 2RFA, then the resulting automaton with two-sided acceptance is also reversible.
\end{claim}
\begin{proof}
    Let $\mathcal{A} = (\Sigma, Q, q_0, \delta, F)$ be a 2DFA. Then $\mathcal{B} = (\Sigma, Q, q_0, \delta')$ is a 2DFA with two-sided acceptance with the same set of states recognizing the same language. The transition function $\delta'$ is defined similarly to $\delta$ with extra transitions at the right end-marker from accepting states of $\mathcal{A}$ moving automaton to the right beyond the input string in the same state.
\end{proof}

Consider any monogenic semigroup $S = \langle s \rangle$, that is, $S = \{ s^1, s^2, \ldots\}$. If it is finite, it has an index (the least positive integer $i$ such that there exists $j > i$ with $s^i = s^j$) and a period (the least positive integer $p$ such that $s^i = s^{i + p}$ for the index $i$).

For any set $N$, the classical monoid of partial transformations $\mathcal{PT}_N$ is defined. It consists of partial functions from $N$ to $N$, with function composition $\circ$ as its operation. For an arbitrary element $h \in \mathcal{PT}_N$, its $m$-th power is denoted by $h^m = \underbrace{h \circ \ldots \circ h}_m$.

For each $h \in \mathcal{PT}_N$, the notions of tails and cycles can also be defined. An $h$-cycle of the partial transformation $h$ is a set of elements $\{ n_0, \ldots, n_{k - 1} \} \subseteq N$ such that the equality $h(n_i) = n_{(i + 1) \bmod k}$ holds for every $i$ satisfying $0 \leqslant i \leqslant k - 1$. The $h$-tails are the inclusion-maximal paths consisting of elements of $N$ that do not belong to any cycle. Note that each tail leads either to a cycle or to a vertex at which $h$ is undefined. In the latter case, it is an orphan $h$-tail. The index and period of the subsemigroup of $\mathcal{PT}_N$ generated by the single element $h$ can be determined from the lengths of the $h$-cycles and $h$-tails.

\begin{lemma}[Kunc and Okhotin~\cite{KuncOkhotin_unary_2DFA_to_sDFA,KuncOkhotin_2DFA_to_sDFA}]
    For any $h \in \mathcal{PT}_N$, the index of the subsemigroup generated by $h$ is equal to the length of the longest $h$-tail (it equals 1 if there is no tail) and its period is equal to the least common multiple of the lengths of all $h$-cycles.
\end{lemma}

To generalize the notion of partial transformations to the two-way case, Kunc and Okhotin~\cite{KuncOkhotin_unary_2DFA_to_sDFA,KuncOkhotin_2DFA_to_sDFA} define a semigroup of two-way transformations. Its elements are partial transformations on the set $\{ \rhd, \lhd \} \times \{ 1, \ldots, n \}$, where $n$ is the number of states in the given 2DFA with two-sided acceptance. Elements $(\rhd, i)$ indicate that the automaton has begun a computation on a substring of an input string by making a left-to-right transition onto its first symbol. Similarly, elements $(\lhd, j)$ correspond to a computation following after a right-to-left transition onto the last symbol. When a 2DFA with two-sided acceptance finishes its computation on a substring by leaving it to the right, it also comes in a state $(\rhd, i)$, and it comes in a state $(\lhd, j)$ after leaving the input string to the left. Next, define $N_{\rhd} = \{ \rhd \} \times \{ 1, \ldots, n \}$ and $N_{\lhd} = \{ \lhd \} \times \{ 1, \ldots, n \}$. If elements $\alpha, \beta \in N$ both belong to the same set, either $N_{\rhd}$ or $N_{\lhd}$, it is denoted by $\alpha \sim \beta$. Otherwise, it is denoted by $\alpha \not\sim \beta$.
\begin{definition}[Kunc and Okhotin~\cite{KuncOkhotin_unary_2DFA_to_sDFA,KuncOkhotin_2DFA_to_sDFA}]
    Let $\mathcal{A} = (\Sigma, Q, q_1, \delta)$ be a 2DFA with $Q = \{ q_1, \ldots, q_n \}$, let $w \in (\Sigma \cup \{{\vdash}, {\dashv}\})^+$ be a nonempty string. Then the behaviour of $\mathcal{A}$ on $w$ is a two-way transformation $f_w^{\mathcal{A}}$ on $\{ 1, \ldots, n \}$ defined as follows:
    \begin{align*} 
        f_w^{\mathcal{A}}(\rhd, i) &=
        \begin{cases}
            (\rhd, j),
                & \text{if } \delta_w^*(q_i, 0) = (q_j, |w|),
            \\
            (\lhd, j),
                & \text{if } \delta_w^*(q_i, 0) = (q_j, -1),
            \\
            \text{undefined},
                & \text{if } \delta_w^*(q_i, 0) \text{ is undefined}.
        \end{cases}
        \\
        f_w^{\mathcal{A}}(\lhd, i) &=
        \begin{cases}
            (\rhd, j),
                & \text{if } \delta_w^*(q_i, |w| - 1) = (q_j, |w|),
            \\
            (\lhd, j),
                & \text{if } \delta_w^*(q_i, |w| - 1) = (q_j, -1),
            \\
            \text{undefined},
                & \text{if } \delta_w^*(q_i, |w| - 1) \text{ is undefined}.
        \end{cases}
    \end{align*}
\end{definition}

In the case of 2RFA, a two-way transformation describing its behaviour is injective. Also, its image is a subset of $N$ of direction-determinate elements.
\begin{claim}\label{claim:2RFA-f-properties}
    Consider a 2RFA with two-sided acceptance $\mathcal{A}$ with the set of states $Q = Q_{+1} \cup Q_{-1}$, whereas $Q_{+1} = \{ q_1, \ldots, q_k \}$ and $Q_{-1} = \{ p_{k + 1}, \ldots, p_{k + \ell} \}$. Let $f = f^{\mathcal{A}}_w$ be the two-way transformation describing behaviour of the 2RFA on some string $w \in \{ a, {\vdash}, {\dashv} \}^+$. Define a set $M = \{ \rhd \} \times \{ 1, \ldots, k \} \cup \{ \lhd \} \times \{ k + 1, \ldots, k + \ell \}$. Then
    \begin{itemize}
        \item the function $f$ in injective on $M$,
        \item the image of $f$ is a subset of $M$.
    \end{itemize}
\end{claim}
\begin{proof}
    If the 2RFA $\mathcal{A}$ starts its computation on the string $w$ in different states from $M$, then it must leave the string in distinct states, because its transitions are reversible. Hence, the function $f$ is indeed injective on $M$.

    The automaton $\mathcal{A}$ can leave the string to the right only in states from $Q_{+1}$, because before that it makes a left-to-right transition. Analogously, the 2RFA can leave the string $w$ to the left only in states from $Q_{-1}$. Hence, the image of $f$ is indeed a subset of $M$.
\end{proof}

It remains to define an operation on two-way transformations. The product $\bullet$ defines the two-way transformation describing the behaviour of a 2DFA with two-sided acceptance on the concatenation of two strings. This operation is unrelated to the function composition $\circ$, the operation in the monoid of partial transformations. The product $\bullet$ is defined by Kunc and Okhotin~\cite{KuncOkhotin_unary_2DFA_to_sDFA,KuncOkhotin_2DFA_to_sDFA} and has the following property.
\begin{proposition}[Kunc and Okhotin~\cite{KuncOkhotin_unary_2DFA_to_sDFA,KuncOkhotin_2DFA_to_sDFA}]
    Let $u, v \in (\Sigma \cup \{ {\vdash}, {\dashv} \})^+$ be nonempty strings. Then $f_{uv}^{\mathcal{A}} = f_v^{\mathcal{A}} \bullet f_u^{\mathcal{A}}$. 
\end{proposition}

Let $\mathcal{TT}_n$ be the set of two-way transformations on $\{ 1, \ldots, n \}$. The operation $\bullet$ defines the structure of a semigroup.
\begin{proposition}[Kunc and Okhotin~\cite{KuncOkhotin_unary_2DFA_to_sDFA,KuncOkhotin_2DFA_to_sDFA}]
    The set $\mathcal{TT}_n$ equipped with the product $\bullet$ is a semigroup.
\end{proposition}

Elements of the semigroup $\mathcal{TT}_n$ are also regarded as partial transformations on the set $N$, so a new notation for powers by $\bullet$ is needed. The product $\underbrace{f \bullet f \bullet \ldots \bullet f}_{m}$ is then denoted by $f^{\bullet m}$.

The notion of distance travelled so far is introduced for $f = f_w^{\mathcal{A}}$ for some $\mathcal{A}$ and $w$.
\begin{definition}[Kunc and Okhotin~\cite{KuncOkhotin_unary_2DFA_to_sDFA,KuncOkhotin_2DFA_to_sDFA}]
    For every $\alpha \in N$ and $i \geq 0$, such that $f^i(\alpha)$ is defined, let
    \begin{equation*}
        d(\alpha, i) = \left|\{j \mid 1 \leq j \leq i,\ f^j(\alpha) \sim \alpha\}\right| - \left|\{j \mid 1 \leq j \leq i,\ f^j(\alpha) \not\sim \alpha\}\right|.
    \end{equation*}
\end{definition}

Next, let $\widetilde{f}$ be a partial transformation on the set $N$ for $f^{\mathcal{A}}_w \in \mathcal{TT}_n$. It describes the state in which the automaton leaves a copy of the string $w$ after starting the computation at its opposite side in a computation on the infinite string $\ldots www \ldots$.
\begin{definition}[Kunc and Okhotin~\cite{KuncOkhotin_unary_2DFA_to_sDFA,KuncOkhotin_2DFA_to_sDFA}]
    For every $f = f_u^{\mathcal{A}}$, define a partial transformation $\widetilde{f} \in \mathcal{PT}_N$ by the rule $\widetilde{f}(\alpha) = f^i(\alpha)$, where $i \in \mathbb{N}$ is the smallest number with $d_f(\alpha, i) = 1$. If such an $i$ does not exist, $\widetilde{f}(\alpha)$ is undefined.
\end{definition}

The following lemma proved by Kunc and Okhotin~\cite{KuncOkhotin_unary_2DFA_to_sDFA,KuncOkhotin_2DFA_to_sDFA} shows that if computations on a string $w$ starting at opposite sides leave the string in the same direction and in the same state, then from at least one of these states the automaton cannot advance arbitrarily far in the required direction in a computation on the infinite string $\ldots www \ldots$ (that is, at least one of these two states belongs to an orphan tail).
\begin{lemma}[Kunc and Okhotin~\cite{KuncOkhotin_unary_2DFA_to_sDFA,KuncOkhotin_2DFA_to_sDFA}]\label{lemma:alpha-not-sim-beta-orphan-tail}
    Let $\alpha, \beta \in N$ be such that $\alpha \not\sim \beta$ and there exist $i, j \geq 0$ with $f^i(\alpha) = f^j(\beta)$. Then either $\alpha$ or $\beta$ belongs to an orphan $\tilde{f}$-tail.
\end{lemma}

Now consider a unary 2DFA $\mathcal{A}$ with two-sided acceptance and with $n$ states, and let its behaviour on a single symbol from the alphabet be described by the two-way transformation $f^{\mathcal{A}}_a \in \mathcal{TT}_n$. The following lemma proved by Kunc and Okhotin relates the behaviour of the automaton on a unary string to the partial transformation $\widetilde{f^{\mathcal{A}}_a}$. In particular, it describes the connection between $\left( f^{\mathcal{A}}_a \right)^{\bullet \ell}$ and $\left( \widetilde{f^{\mathcal{A}}_a} \right)^\ell$: the lemma implies that if $\left( f^{\mathcal{A}}_a \right)^{\bullet \ell}(\rhd, q) = (\rhd, r)$, then $\left( \widetilde{f^{\mathcal{A}}_a} \right)^{\ell}(\rhd, q) = (\rhd, r)$.
\begin{lemma}[Kunc and Okhotin~\cite{KuncOkhotin_unary_2DFA_to_sDFA,KuncOkhotin_2DFA_to_sDFA}]\label{lem:f-bullet-and-f-tilde-connection}
    Let $f \in \mathcal{TT}_n$ be the behaviour of a unary 2DFA $\mathcal{A}$ on the letter and let $\ell \geq 1$. Let $q_j$ be the state of $\mathcal{A}$ when it reaches position $k + \ell$ for the first time, starting from a configuration $(q_i, k)$. If no end marker was visited before reaching the configuration $(q_j, k + \ell)$, then $\tilde{f}^{\ell}(\rhd, i) = (\rhd, j)$. Symmetrically, let $q_j$ be the state of $\mathcal{A}$ when it reaches position $k - \ell$ for the first time, starting from a configuration $(q_i, k)$. If no end marker was visited before reaching the configuration $(q_j, k - \ell)$, then $\tilde{f}^{\ell}(\lhd, i) = (\lhd, j)$.
\end{lemma}

Let $\widetilde{C}$ be the subset of $N$ consisting of all elements of $\widetilde{f}$-cycles. Let $\ell$ be the length of the longest $\widetilde{f}$-tail. Several auxiliary lemmata are proved below.
\begin{lemma}\label{lemma:reaching_C_by_a_ell}
    Let $\mathcal{A}$ be a unary 2DFA with two-sided acceptance. If $f^{\mathcal{A}}_{{\vdash}a^\ell}(\rhd, i) = (\rhd, j)$, then $(\rhd, j) \in \widetilde{C}$. Analogously, if $f^{\mathcal{A}}_{a^\ell{\dashv}}(\lhd, i) = (\lhd, j)$, then $(\lhd, j) \in \widetilde{C}$.
\end{lemma}
\begin{proof}
    Let $f^{\mathcal{A}}_{{\vdash}a^{\ell}}(\rhd, i) = (\rhd, j)$. Then the automaton $\mathcal{A}$ comes to the configuration $(\ell + 1, p_j)$ after reading the string ${\vdash}a^\ell$ from left to right starting in the configuration $(0, p_i)$ at the left end-marker. Let the 2DFA visit the left end-marker for the last time in a configuration $(0, p_{i'})$ and makes a transition to a configuration $(1, p_{j'})$ afterwards. It is true that the automaton $\mathcal{A}$ reads $a^\ell$ and comes to the configuration $(\ell + 1, p_j)$ from the configuration $(1, p_{j'})$ without returning to the left end-marker. By Lemma~\ref{lem:f-bullet-and-f-tilde-connection}, it is true that $\widetilde{f}^{\ell}(\rhd, j') = (\rhd, j)$. As $\ell$ is the length of the longest $\widetilde{f}$-tail, it holds that $\widetilde{f}^{\ell}(\rhd, j') \in \widetilde{C}$, hence $(\rhd, j) \in \widetilde{C}$.
\end{proof}

\begin{lemma}\label{lemma:cannot-return-from-far-configuration}
    Let $\mathcal{A}$ be a unary 2DFA with two-sided acceptance. In a computation on an input string ${\vdash} a^m {\dashv}$ with $m \geqslant \ell$ starting at the left end-marker, if the automaton comes to a configuration $(\ell, q_j)$, then it cannot return to the left end-marker before visiting the right end-marker.

    Similarly, if the automaton comes to a configuration $(m + 1 - \ell, q_j)$, then it cannot return to the right end-marker before visiting the left end-marker.
\end{lemma}
\begin{proof}
    For the sake of contradiction, suppose that in some computation on the string ${\vdash} w {\dashv}$, the automaton $\mathcal{A}$ reaches the configurations $(0, q_i)$, $(\ell, q_j)$ and $(0, q_k)$ in this order. It can be assumed that the automaton does not visit the left end-marker between these configurations in the computation. By Lemma~\ref{lem:f-bullet-and-f-tilde-connection}, it is follows that $\widetilde{f}^\ell(\rhd, i) = (\rhd, j)$, and also $\widetilde{f}^{\ell}(\lhd, j) = (\lhd, k)$. As $\ell$ is the length of the longest $\widetilde{f}$-tail, the element $(\rhd, j)$ belongs to some $\widetilde{f}$-cycle. Then, note that the element $(\lhd, j)$ belongs to an orphan $\widetilde{f}$-tail. Indeed, as $f$ describes behaviour of the 2DFA on the symbol $a$, it holds that $f(\rhd, j) = f(\lhd, j)$, and by Lemma~\ref{lemma:alpha-not-sim-beta-orphan-tail}, at least one element $(\rhd, j)$ or $(\lhd, j)$ belongs to an orphan $\widetilde{f}$-tail. As the element $(\rhd, j)$ is in $\widetilde{f}$-cycle, the desired element is $(\lhd, j)$. As $\ell$ is the length of the longest $\widetilde{f}$-tail, the value $\widetilde{f}^{\ell}(\lhd, j)$ cannot be defined, a contradiction.

    The second case is proved in the same way.
\end{proof}

In the next lemmata, a structure of $f$-cycles and $\widetilde{f}$-cycles is investigated.
\begin{lemma}[Kunc and Okhotin~\cite{KuncOkhotin_unary_2DFA_to_sDFA,KuncOkhotin_2DFA_to_sDFA}]\label{lemma:length-of-widetilde-cycle}
    Let $\alpha \in N$ belong to an $\tilde{f}$-cycle consisting of nodes from an $f$-cycle $T$. Then the length of the $\tilde{f}$-cycle of $\alpha$ is $|\{\gamma \in T \mid \gamma \sim \alpha\}| - |\{\gamma \in T \mid \gamma \nsim \alpha\}|$. Additionally, if $\beta \in N$ belongs to $T$ and satisfies $\alpha \nsim \beta$, then $\beta$ belongs to an $\tilde{f}$-tail.
\end{lemma}

\begin{lemma}[Kunc and Okhotin~\cite{KuncOkhotin_unary_2DFA_to_sDFA,KuncOkhotin_2DFA_to_sDFA}]\label{lemma:at-least-one-widetilde-f-cycle-in-f-cycle}
    Let $T$ be an $f$-cycle, such that $|T \cap N_{\triangleright}| > |T \cap N_{\triangleleft}|$. Then there exists an $\tilde{f}$-cycle of length $|T \cap N_{\triangleright}| - |T \cap N_{\triangleleft}|$ consisting of some of the nodes from $T \cap N_{\triangleright}$. The symmetric statement holds for $|T \cap N_{\triangleright}| < |T \cap N_{\triangleleft}|$.
\end{lemma}

In the transformation of 2DFA to sDFA, only elements of $\widetilde{f}$-cycles can be useful, because they describe advancing in the same direction over an input string. The following lemma shows that all useful elements of an $f$-cycle belong to one $\widetilde{f}$-cycle.
\begin{lemma}\label{lemma:at-most-one-widetilde-f-cycle-in-f-cycle}
    Every $f$-cycle contains at most one $\widetilde{f}$-cycle.
\end{lemma}
\begin{proof}
    For the sake of contradiction, suppose that some $f$-cycle $T$ contains two $\widetilde{f}$-cycles $\widetilde{T}_1$ and $\widetilde{T}_2$. Consider $\alpha \in \widetilde{T}_1$, and let $\beta, \beta' \in \widetilde{T}_2$ satisfy the following properties:
    \begin{itemize}
        \item $\widetilde{f}(\beta) = \beta'$,
        \item $f^i(\beta) = \alpha$ for the least possible $i$,
        \item $f^j(\alpha) = \beta'$ for the least possible $j$,
        \item $d(\beta, k) \leqslant 0$ for each $k$, where $0 \leqslant k < i + j$.
    \end{itemize}
    
    \begin{figure}
        \centering
        \includegraphics[scale=0.7]{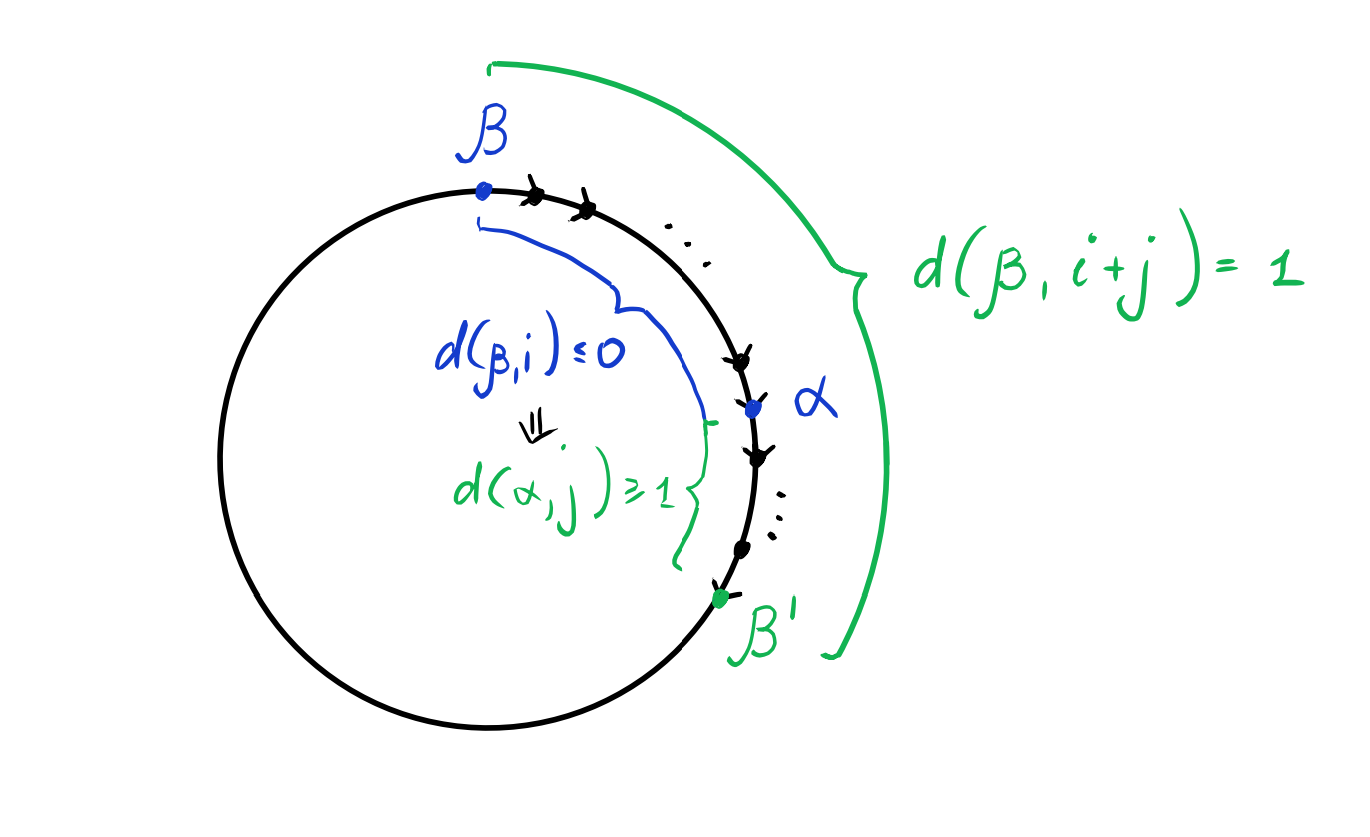}
        \caption{Arrangement of $\alpha$, $\beta$ and $\beta'$ within the same $f$-cycle.}
        \label{fig:at-most-one-f-tilde-cycle}
    \end{figure}
    
    Such elements $\beta$ and $\beta'$ exist for every $\alpha$; their arrangement in the $f$-cycle is shown in Figure~\ref{fig:at-most-one-f-tilde-cycle}. Now note that $d(\beta, i) \leqslant 0$ and $d(\beta, i + j)  = 1$ by the choice of $\beta$ and $\beta'$. Since
    \begin{equation*}
        d(\beta, i + j) = d(\beta, i) + d(f^i(\beta), j) = \overbrace{d(\beta, i)}^{\leqslant 0} + d(\alpha, j) = 1,
    \end{equation*}
    it is true that $d(\alpha, j) \geqslant 1$. Hence, $\widetilde{f}^{d(\alpha, j)}(\alpha) = \beta'$ that is $\alpha$ actually belongs to the $\widetilde{f}$-cycle $T_2$.
\end{proof}

The preceding lemmata yield the following lemma, which is useful for bounding the number of states of the sDFA constructed for a 2DFA.
\begin{lemma}\label{lemma:counting-elements-not-in-widetilde-f-cycles}
    Let $T$ be an $f$-cycle. Then
    \begin{itemize}
        \item if $|T \cap N_{\rhd}| \geqslant |T \cap N_{\lhd}|$, then there are exactly $2|T \cap N_{\lhd}|$ elements in $T$ which do not belong to any of $\widetilde{f}$-cycles,
        \item if $|T \cap N_{\rhd}| \leqslant |T \cap N_{\lhd}|$, then there are exactly $2|T \cap N_{\rhd}|$ elements in $T$ which do not belong to any of $\widetilde{f}$-cycles,
    \end{itemize}
\end{lemma}
\begin{proof}
    Consider the case where $|T \cap N_{\rhd}| > |T \cap N_{\lhd}|$; the cases of equality and the reverse inequality are proved similarly. By Lemma~\ref{lemma:at-least-one-widetilde-f-cycle-in-f-cycle} and Lemma~\ref{lemma:at-most-one-widetilde-f-cycle-in-f-cycle}, there is exactly one $\widetilde{f}$-cycle in $T$, and its length is equal to $|T \cap N_{\rhd}| - |T \cap N_{\lhd}|$, by Lemma~\ref{lemma:length-of-widetilde-cycle}. Hence, the number of elements from $T$ are not belonging to any $\widetilde{f}$-cycle is
    \begin{multline*}
        |T| - \left( |T \cap N_{\rhd}| - |T \cap N_{\lhd}| \right)
            = \\ =
        \left( |T \cap N_{\rhd}| + |T \cap N_{\lhd}| \right) - \left( |T \cap N_{\rhd}| - |T \cap N_{\lhd}| \right)
            = \\ =
        2|T \cap N_{\lhd}|.
    \end{multline*}
    This finishes the proof of the lemma.
\end{proof}

Kunc and Okhotin~\cite{KuncOkhotin_unary_2DFA_to_sDFA,KuncOkhotin_2DFA_to_sDFA} showed that any 2DFA can be transformed into an sDFA with one additional state. In the case of 2RFA, it turns out that the upper bound on the number of states of the resulting sDFA can be improved by taking into account the number of irreversible transitions in the sDFA. To formalize the notion of the number of irreversible transitions, first introduce notation for the transition function. Let $\delta$ be the transition function of an sDFA over an alphabet $\Sigma$. Then $\delta_a \colon Q \to Q$ denotes the transition function on the symbol $a \in \Sigma \cup \{ {\vdash}, {\dashv} \}$, and for every state $q$ of the sDFA, if $\delta_a(q) = r$, then $\delta(q, a) = (r, d(r))$. The \emph{degree of irreversibility} by the symbol $a$ is defined as the value
\begin{equation*}
    | \Dom \delta_a | - | \Image \delta_a |.
\end{equation*}
If the sDFA is reversible, then this difference is zero for every symbol $a$. If this difference is one, then there are exactly two transitions of the sDFA on the symbol $a$ that lead from distinct states to the same state. Now a notion of the degree of irreversibility is introduced for sDFA; this is a sum
\begin{equation*}
    \sum\limits_{a \in \Sigma \cup \{ {\vdash}, {\dashv} \}} | \Dom \delta_a | - | \Image \delta_a |.
\end{equation*}
It turns out, if the sDFA sticks many transitions, then it has not so many states. A connection between the size of the resulting sDFA constructed for a 2RFA by the transformation studied by Kunc and Okhotin~\cite{KuncOkhotin_unary_2DFA_to_sDFA,KuncOkhotin_2DFA_to_sDFA} and the number of the irreversible transitions is described in the following lemma in details. In the present paper, it is also important that the resulting sDFA has a bijective transition function by the symbol from the alphabet. This can be ensured if the 2RFA and the sDFA are required to behave identically only on sufficiently long strings.

Similar transformations of unary two-way automata to sweeping automata were also studied by Mereghetti and Pighizzini~\cite{MereghettiPighizzini2001} and by Geffert et al.~\cite{GeffertMereghettiPighizzini2003} for unary 2NFA. The transformation described in the lemma below guarantees that the resulting automaton is deterministic at the end-markers and reversible on the symbol from the alphabet. This distinguishes the result obtained in the present paper from the transformations in the cited papers.
\begin{lemma}\label{lemma:unary-2RFA-to-unary-sDFA}
    Let $n \geqslant 1$. For every unary 2RFA $\mathcal{A}$ with $n$ states, there is an sDFA with $m$ states and with the transition function $\delta$ such that
    \begin{itemize}
        \item the function $\delta_a$ is bijective,
        \item the degree of irreversibility of the sDFA is at most $n - m$, that is $\sum_{x \in \{ a, {\vdash}, {\dashv} \} } | \Dom \delta_x | - | \Image \delta_x | \leqslant n - m$.
    \end{itemize}
    And also, there exists $\ell \leqslant n$ such that $L(\mathcal{A}) \cap \{ a \}^{\geqslant \ell} = L(\mathcal{B}) \cap \{ a \}^{\geqslant \ell}$.
\end{lemma}
\begin{proof}
    Let a 2RFA be given. By Claim~\ref{claim:2DFA-to-two-side-acceptance-2DFA}, It can be transformed to a 2RFA $\mathcal{A} = (\{ a \}, P, p_1, \gamma)$ with two-sided acceptance with the same set of states recognizing the same language. The 2RFA's set of states can be split into $P = P_+ \cup P_+$, where $P_+$ is the set of states reached by left-to-right transitions of the 2RFA, and $P_-$ is the set of states in which the 2RFA comes after a transition to the left. Let the states of the 2RFA be numbered as $P = \{ p_1, \ldots, p_n \}$, whereas $P_+ = \{ p_1, \ldots, p_k \}$, and $P_- = \{ p_{k + 1}, \ldots, p_{k + \ell} \}$, and $k + \ell = n$. Let the two-way transformation describing behaviour of the automaton $\mathcal{A}$ on the symbol $a$ be denoted as $f = f^{\mathcal{A}}_a$. The function $f$ is defined on the set $N = \{ \rhd, \lhd \} \times \{ 1, \ldots, n \}$. Let $M$ denote the set $M = \{ \rhd \} \times \{ 1, \ldots, k \} \cup \{ \lhd \} \times \{ k + 1, \ldots, k + \ell \}$ of direction-determinate elements.
    
    Let a sDFA $\mathcal{B} = (\{ a \}, \widetilde{C}, c_0, \delta, F)$ be defined. Its set of states can also be split into sets $\widetilde{C}_{+1}$ and $\widetilde{C}_{-1}$ defined as follows:
    \begin{align*}
        \widetilde{C}_{+1} &= \widetilde{C} \cap N_{\rhd},
        \\
        \widetilde{C}_{-1} &= \widetilde{C} \cap N_{\lhd},
    \end{align*}
    where $\widetilde{C}$ is the set of all $\widetilde{f}$-cycles.
    
    Note that the sets of states $\widetilde{C}_{+1}$ and $\widetilde{C}_{-1}$ are subsets of $P_{+1}$ and $P_{-1}$ respectively in some sense. Indeed, by Claim~\ref{claim:2RFA-f-properties}, each $\widetilde{f}$-cycle is a subset either of $N_{\rhd}$ or of $N_{\lhd}$ and $\Image \widetilde{f} \subseteq M$, so
    \begin{align*}
        \widetilde{C}_{+1} &= \widetilde{C} \cap M_{\rhd} \subseteq \{ \rhd \} \times \{ 1, \ldots, k \},
        \\
        \widetilde{C}_{-1} &= \widetilde{C} \cap M_{\lhd} \subseteq \{ \lhd \} \times \{ k + 1, \ldots, k + \ell \}.
    \end{align*}

    The goal is to define the transitions of the sDFA so that there exists a constant $\ell \leqslant |P|$, where $|P| = n$, such that the automata $\mathcal{A}$ and $\mathcal{B}$ accept the same strings of length at least $\ell$, that is, $L(\mathcal{A}) \cap a^{\geqslant \ell} = L(\mathcal{B}) \cap a^{\geqslant \ell}$. The length of the longest $\widetilde{f}$-tail can be taken as the value of $\ell$. Every $\widetilde{f}$-tail is a subset either of $N_{\rhd}$ or of $N_{\lhd}$, hence $\ell \leqslant n$.
    
    Let the initial state $c_0$ be defined. The automaton $\mathcal{A}$ starts its computation on the input string ${\vdash} w {\dashv}$ at the left end-marker in state $p_1$. The outcome of this computation is given by the value $f^{\mathcal{A}}_{{\vdash}w{\dashv}}(\rhd, 1)$. Since there is no guarantee that $(\rhd, 1) \in \widetilde{C}$, it is not possible just to set $c_0 = (\rhd, 1)$. Consider the value $f^{\mathcal{A}}_{{\vdash}a^\ell}(\rhd, 1)$. If it is undefined, then all strings of length at least $\ell$ are rejected by the automaton $\mathcal{A}$: during its computation on any such string, the automaton encounters an undefined transition at the left end-marker or on one of the first $\ell$ symbols of the input string. Hence, the given 2RFA recognizes a finite language, and the desired sDFA $\mathcal{B}$ is a one-state automaton accepting no strings: the equality $L(\mathcal{A}) \cap a^{\geqslant \ell} = L(\mathcal{B}) \cap a^{\geqslant \ell}$ holds. Now suppose that the value $f^{\mathcal{A}}_{{\vdash}a^\ell}(\rhd, 1)$ is defined and equals $(\lhd, i)$ for some $i$ satisfying $k + 1 \leqslant i \leqslant n$. Similarly to the previous case, the 2RFA accepts every input string of length at least $\ell$ without moving beyond its $\ell$-th symbol. In this case, the sDFA $\mathcal{B}$ is a one-state automaton accepting all strings, and the equality $L(\mathcal{A}) \cap a^{\geqslant \ell} = L(\mathcal{B}) \cap a^{\geqslant \ell}$ holds too.
    
    The most interesting case concerns the value of $f^{\mathcal{A}}_{{\vdash}a^\ell}(\rhd, 1)$ is defined and equal to $(\rhd, i)$ for some $i$ satisfying $1 \leqslant i \leqslant k$. Then define $c_0 = (\rhd, j)$, where $\widetilde{f}^\ell(\rhd, j) = (\rhd, i)$. Note that the element $(\rhd, j)$ with $\widetilde{f}^\ell(\rhd, j) = (\rhd, i)$ exists. Indeed, as $f^{\mathcal{A}}_{{\vdash}a^\ell}(\rhd, 1) = (\rhd, i)$, it is true that $(\rhd, i) \in \widetilde{C}$, by Lemma~\ref{lemma:reaching_C_by_a_ell}. Hence, it is possible to step back by $\ell$ symbols in the $\widetilde{f}$-cycle $(\rhd, i)$ belongs to and come in the element $(\rhd, j)$ such that $\widetilde{f}^\ell(\rhd, j) = (\rhd, i)$. This also implies $(\rhd, j) \in \widetilde{C}$, hence the initial state $c_0 = (\rhd, j)$ is indeed in the sDFA's set of states, that is $c_0 \in \widetilde{C}$.

    Next, let the sDFA's transition function on $a$ be defined. The automaton $\mathcal{B}$ moves forward in the current $\widetilde{f}$-cycle by reading each symbol of the input string:
    \begin{align*}
        \delta_a((\rhd, i)) &= \widetilde{f}(\rhd, i), && \forall (\rhd, i) \in \widetilde{C}_{+1}, 
        \\
        \delta_a((\lhd, j)) &= \widetilde{f}(\lhd, j), && \forall (\lhd, j) \in \widetilde{C}_{-1}.
    \end{align*}
    As the function $\widetilde{f}$ is bijective on the set $\widetilde{C}$ of all $\widetilde{f}$-cycles, so is the function $\delta_a$. That is, the sDFA's transitions on the symbol $a$ are reversible.

    Now let the transitions at the end-markers be defined:
    \begin{align*}
        \delta_{\vdash}(c_0) &= c_0;
        \\
        \delta_{\vdash}((\lhd, i)) &=
        \begin{cases}
            (\rhd, j), & \text{if } \exists j': f^{\mathcal{A}}_{{\vdash}a^\ell}(\rhd, i) = (\rhd, j'), \text{ and } \widetilde{f}^\ell(\rhd, j) = (\rhd, j'),
            \\
            \text{undefined}, & \text{otherwise};
        \end{cases}
        \\
        \delta_{\dashv}((\rhd, i)) &=
        \begin{cases}
            (\lhd, j), & \text{if } \exists j': f^{\mathcal{A}}_{a^\ell{\dashv}}(\lhd, i) = (\lhd, j'), \text{ and } \widetilde{f}^\ell(\lhd, j) = (\lhd, j'),
            \\
            \text{undefined}, & \text{otherwise}.
        \end{cases}
    \end{align*}
    Next, the transition functions at the end-markers are proved to map states to the set $\widetilde{C}$. The value $\delta_{\vdash}((\lhd, i))$ is defined and equal to $(\rhd, j)$ only if there exists $j'$ such that $f^{\mathcal{A}}_{{\vdash}a^\ell}(\rhd, i) = (\rhd, j')$, and $\widetilde{f}^\ell(\rhd, j) = (\rhd, j')$. It is true that $(\rhd, j') \in \widetilde{C}$, by Lemma~\ref{lemma:reaching_C_by_a_ell}, hence there indeed exists $(\rhd, j) \in \widetilde{C}$ such that $\widetilde{f}^\ell(\rhd, j) = (\rhd, j')$. The value $\delta_{\vdash}((\lhd, i))$ is equal to $(\rhd, j)$, therefore it is indeed in $\widetilde{C}$. The case of the transition function by the right end-marker is proved in the same way.

    Now, let the set of accepting states of the sDFA be defined. These states are effective at the right end-marker.
    \begin{equation*}
        F = \set{(\rhd, i) \in \widetilde{C}}{\exists j: f^{\mathcal{A}}_{a^\ell{\dashv}}(\lhd, i) = (\rhd, j)}
    \end{equation*}

    Note that the automaton $\mathcal{B}$ is direction-determinate and changes a direction of motion only at the end-markers. Hence, it is indeed an sDFA. Next, the constructed sDFA $\mathcal{B}$ and the given 2RFA $\mathcal{A}$ are proved to accept the same strings of the length at least $\ell$. First, an auxiliary claim is proved.
    \begin{claim}\label{claim:2RFA-and-sDFA-traversals-from-right-end-marker-are-same}
        Fix a unary string of the length at least $\ell$. Let the 2RFA come to a configuration $(|w| + 1, p_i)$ and the sDFA come to a configuration $(|w| + 1, (\rhd, i))$ at the right end-marker in their computations on the string. It is true that
        \begin{itemize}
            \item if the sDFA rejects or accepts the input string at the right end-marker, then the 2RFA also rejects or accepts correspondingly in its computation;
            \item if the sDFA reads the input string from right to left and comes at the left end-marker in a configuration $(0, (\lhd, j))$, then the 2RFA also comes to a configuration $(0, p_j)$ in its computation at some moment.
        \end{itemize}
    \end{claim}
    \begin{proof}
        Suppose that the sDFA rejects the string at the right end-marker. By the definition of the function $\delta_{\dashv}$, this means that there is no $j'$ such that $f^{\mathcal{A}}_{a^\ell{\dashv}}(\lhd, i) = (\lhd, j')$. Thus, the value $f^{\mathcal{A}}_{a^\ell{\dashv}}(\lhd, i)$ is either undefined or equal to $(\rhd, j)$ for some $j$. Note that the latter case is impossible, since the sDFA would then accept at the right end-marker, as the state $(\rhd, i)$ is accepting by definition. Hence, the value $f^{\mathcal{A}}_{a^\ell{\dashv}}(\lhd, i)$ is undefined. This means that the 2RFA rejects the input string from the configuration $(|w| + 1, p_i)$ without moving beyond its rightmost $\ell$ symbols.

        Now consider the case of the sDFA accepting at the right end-marker in the state $(\rhd, i)$. By the definition of the accepting states, it follows that $f^{\mathcal{A}}_{a^\ell{\dashv}}(\lhd, i) = (\rhd, j)$ for some $j$. This implies that the 2RFA also accepts the input string from the configuration $(|w| + 1, p_i)$.

        It remains to consider the case of the sDFA reaching the left end-marker after visiting the configuration $(|w| + 1, (\rhd, i))$. Suppose that it comes from the configuration $(|w| + 1, (\rhd, i))$ to a configuration $(0, (\lhd, j))$ without visiting the left end-marker in between. Let $\delta_{\dashv}((\rhd, i)) = (\lhd, i')$. By the definition of the transition function of the sDFA, there exists $j'$ such that $f^{\mathcal{A}}_{a^\ell{\dashv}}(\lhd, i) = (\lhd, j')$ and $\widetilde{f}^\ell(\lhd, i') = (\lhd, j')$. Hence, after reading the rightmost $\ell$ symbols of the string $w$, the sDFA reaches the configuration $(|w| - \ell, (\lhd, j'))$. At the same time, the 2RFA also comes from the configuration $(|w| + 1, p_i)$ to the configuration $(|w| - \ell, p_{j'})$, making a leftward move from the $\ell$-th symbol from the end of the string $w$. This follows from the equality $f^{\mathcal{A}}_{a^\ell{\dashv}}(\lhd, i) = (\lhd, j')$. The sDFA then reads the rest of the input string, eventually reaching the configuration $(0, (\lhd, j))$, where $(\lhd, j) = \widetilde{f}^{|w| - \ell}(\lhd, j')$ by the definition of the transition function $\delta_a$ of the sDFA. At the same time, once the 2RFA has visited the configuration $(|w| - \ell, p_{j'})$, it cannot return to the right end-marker without first visiting the left end-marker, by Lemma~\ref{lemma:cannot-return-from-far-configuration}. Together with the fact that $\widetilde{f}^{|w| - \ell}$ is defined on $(\lhd, j')$, this implies that the 2RFA must read all symbols of the string $w$ and reach the configuration $(0, \widetilde{f}^{|w| - \ell}(\lhd, j'))$. Since $\widetilde{f}^{|w| - \ell}(\lhd, j') = (\lhd, j)$, the 2RFA indeed reaches the left end-marker in the configuration $(0, p_j)$.
    \end{proof}

    The next claim can be proved in the same way.
    \begin{claim}\label{claim:2RFA-and-sDFA-traversals-from-left-end-marker-are-same}
        Fix a unary string of the length at least $\ell$. Let the 2RFA come to a configuration $(0, p_i)$ and the sDFA come to a configuration $(0, (\rhd, i))$ at the left end-marker in their computations on the string. It is true that
        \begin{itemize}
            \item if the sDFA rejects the input string at the left end-marker, then the 2RFA also rejects in its computation;
            \item if the sDFA reads the input string from left to right and comes at the right end-marker in a configuration $(|w| + 1, (\lhd, j))$, then the 2RFA also comes to a configuration $(|w| + 1, p_j)$ in its computation at some moment.
        \end{itemize}
    \end{claim}
        
    The constructed sDFA and the given 2RFA are proved to visit the same configurations at the end-markers in the next claim.
    \begin{claim}
        Fix a unary string $w$ of the length at least $\ell$. Let the constructed sDFA visit configurations $(0, (\lhd, i_1))$, \ldots $(0, (\lhd, i_x))$ at the left end-marker and configurations $(|w| + 1, (\rhd, j_1))$, \ldots $(|w| + 1, (\rhd, j_y))$ at the right end-marker for $y - x \in \{ 0, 1 \}$ in the computation on the string ${\vdash} w {\dashv}$. Then, the given 2RFA visits the corresponding configurations $(0, p_{i_1})$, \ldots $(0, p_{i_x})$ and $(|w| + 1, p_{j_1})$, \ldots $(|w| + 1, p_{j_y})$ in its computation on ${\vdash} w {\dashv}$.
    \end{claim}
    \begin{proof}
        Let the sDFA visit the configurations $(0, (\lhd, i_1))$, \ldots $(0, (\lhd, i_x))$ at the left end-marker and configurations $(|w| + 1, (\rhd, j_1))$, \ldots $(|w| + 1, (\rhd, j_y))$ at the right end-marker. By induction, it is proved that if the 2RFA visits configurations
        $(|w| + 1, p_{j_1})$, $(0, p_{i_1})$, \ldots, $(|w| + 1, p_{j_t})$, $(0, p_{i_t})$ in the computation on $w$, then it also reaches a configuration $(|w| + 1, p_{j_{t + 1}})$ (if $t + 1 \leqslant y$) and then a configuration $(0, p_{i_{t + 1}})$ (if  $t + 1 \leqslant x$).

        Base case: if $y \geqslant 1$, then the 2RFA visits the configuration $(|w| + 1, p_{j_1})$, and if $x \geqslant 1$, then it also reaches the configuration $(0, p_{i_1})$. The initial configuration of the 2RFA is $(0, p_1)$. Consider the value $f^{\mathcal{A}}_{{\vdash}w}(\rhd, 1) = f^{\mathcal{A}}_{a^{|w| - \ell}} \bullet f^{\mathcal{A}}_{{\vdash}a^\ell}(\rhd, 1)$. Since the cases of the language recognized by the 2RFA is finite or co-finite have already been considered, the value $f^{\mathcal{A}}_{{\vdash}a^\ell}(\rhd, 1)$ is defined and equals to $(\rhd, i)$ for some $i$. By Lemma~\ref{lemma:reaching_C_by_a_ell}, it is true that $(\rhd, i) \in \widetilde{C}$. Hence, at some point in its computation on ${\vdash}w$, the automaton $\mathcal{A}$ comes to the configuration $(\ell + 1, p_i)$. Note that from this point, the 2RFA cannot return to the left end-marker before reaching the right end-marker, by Lemma~\ref{lemma:cannot-return-from-far-configuration}.
        
        Hence, from the configuration $(\ell + 1, p_i)$, the 2RFA reads the string $w$ to the right and reaches the configuration $(|w| + 1, p_{i'})$ without returning to the left end-marker. By Lemma~\ref{lem:f-bullet-and-f-tilde-connection}, it follows that $\widetilde{f}^{|w| - \ell}(\rhd, i) = (\rhd, i')$. Now note that, by the definition of the initial state of the sDFA, the equality $\widetilde{f}^\ell(c_0) = f^{\mathcal{A}}_{{\vdash}a^\ell}(\rhd, 1)$ holds, and hence $\widetilde{f}^\ell(c_0) = (\rhd, i)$. Thus, the sDFA reads the string $w$ to the right and reaches the configuration $(|w| + 1, \widetilde{f}^{|w| - \ell}(\rhd, i)) = (|w| + 1, (\rhd, i'))$. Therefore, the configurations of the sDFA and the 2RFA at the right end-marker are the same.

        Suppose that $x \geqslant 1$, that is, the sDFA subsequently reaches the configuration $(0, i_1)$ after reading the input string from right to left starting in the configuration $(|w| + 1, j_1)$. Since it has been proved above that the 2RFA also reaches the configuration $(|w| + 1, p_{j_1})$ at some point, Claim~\ref{claim:2RFA-and-sDFA-traversals-from-right-end-marker-are-same} implies that the 2RFA subsequently reaches the configuration $(0, p_{i_1})$ during its computation on the input string. This completes the base case.

        The induction step can be proved in the same way.
    \end{proof}

    The automata $\mathcal{A}$ and $\mathcal{B}$ indeed recognize the same set of strings of length at least $\ell$, by the above claim, Claim~\ref{claim:2RFA-and-sDFA-traversals-from-left-end-marker-are-same} and Claim~\ref{claim:2RFA-and-sDFA-traversals-from-right-end-marker-are-same}
    
    It remains to estimate the number of the constructed sDFA's states, that is the size of $\widetilde{C}$. The more irreversible transitions are in sDFA, the less states the automaton has. It is sufficient to investigate irreversible behaviour at the end-markers, since the function $\delta_a$ by the alphabet symbol is bijective.

    \begin{figure}[t]
        \centering
        \includegraphics[scale=0.5]{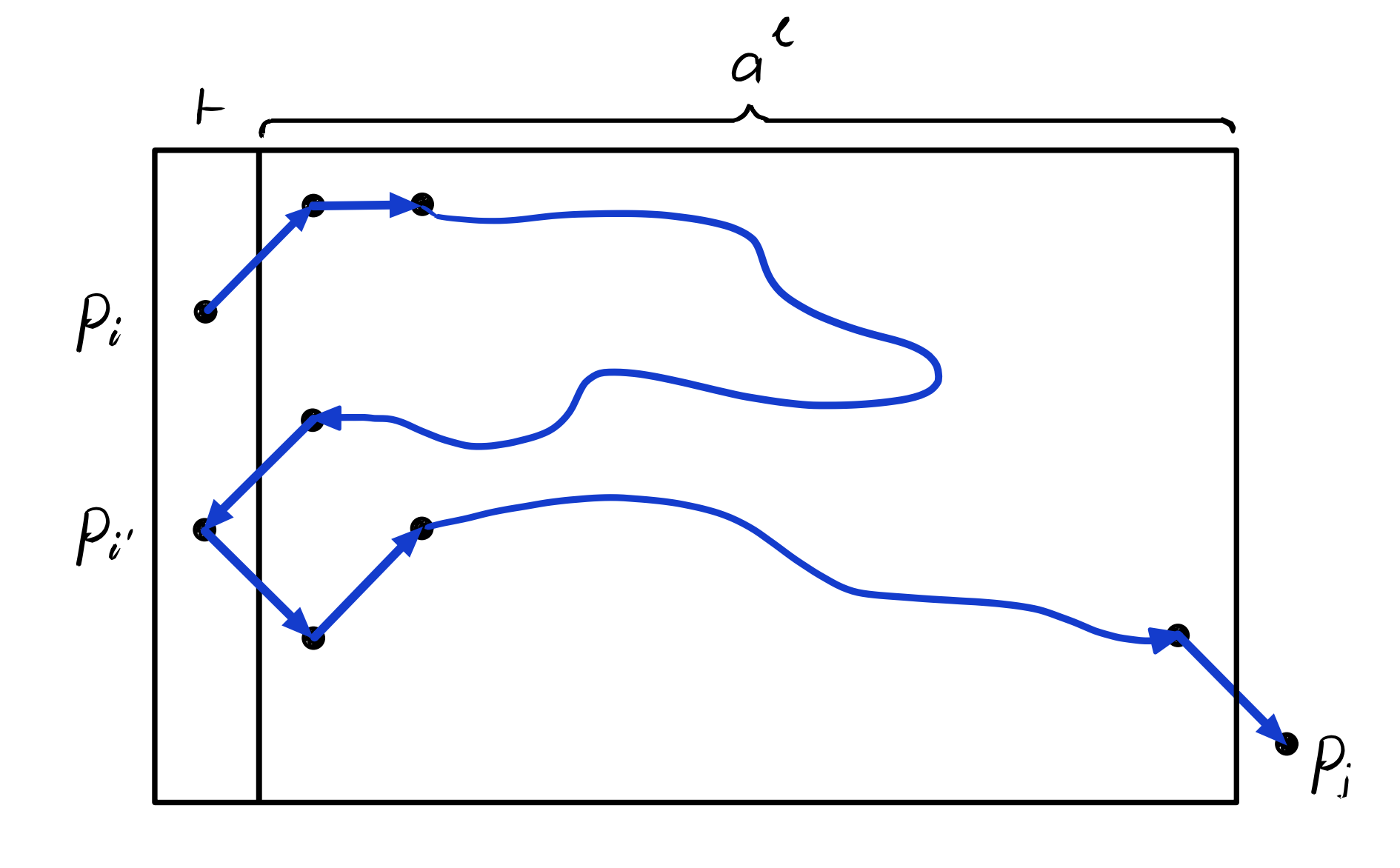}
        \caption{The 2RFA's computation on ${\vdash}a^\ell$ if the values  $f^{\mathcal{A}}_{{\vdash}a^\ell}(\rhd, i)$ and $f^{\mathcal{A}}_{{\vdash}a^\ell}(\rhd, i')$ are equal.}
        \label{fig:returning-to-left-end-marker}
    \end{figure}
    
    \begin{claim}\label{claim:irreversible-behaviour-at-left-end-markers}
        If the values $\delta_{\vdash}((\lhd, i))$ and $\delta_{\vdash}((\lhd, i'))$ are both defined end equal, then the values $f^{\mathcal{A}}_{{\vdash}a^\ell}(\rhd, i)$ and $f^{\mathcal{A}}_{{\vdash}a^\ell}(\rhd, i')$ are also defined and equal. In addition, the 2RFA returns to the left end-marker before leaving the input string to the right in a computation on ${\vdash}a^\ell$ from one of the configurations $(0, p_i)$ and $(0, p_{i'})$.
    \end{claim}
    \begin{proof}
        By the definition of $\delta_{\vdash}$. Let the values $\delta_{\vdash}((\lhd, i))$ and $\delta_{\vdash}((\lhd, i'))$ be defined and equal to $(\rhd, j)$ for states $(\lhd, i), (\lhd, i') \in \widetilde{C}_{-1}$. By the definition of $\delta_{\vdash}$, as $\delta_{\vdash}((\rhd, i)) = (\rhd, j)$, it is true that there exists $j'$ for which $f^{\mathcal{A}}_{{\vdash}a^\ell}(\rhd, i) = (\rhd, j')$ and $\widetilde{f}^\ell(\rhd, j) = (\rhd, j')$. Also, as $\delta_{\vdash}((\rhd, i')) = (\rhd, j)$, there exists $k'$ such that $f^{\mathcal{A}}_{{\vdash}a^\ell}(\rhd, i') = (\rhd, k')$ and $\widetilde{f}^\ell(\rhd, j) = (\rhd, k')$. As $\widetilde{f}^\ell(\rhd, j) = (\rhd, j')$ and $\widetilde{f}^\ell(\rhd, j) = (\rhd, k')$ simultaneously, it is true that $(\rhd, j') = (\rhd, k')$. Hence, the following values are also equal: $f^{\mathcal{A}}_{{\vdash}a^\ell}(\rhd, i) = (\rhd, j')$, $f^{\mathcal{A}}_{{\vdash}a^\ell}(\rhd, j) = (\rhd, k')$.

        Now, consider computations of the 2RFA on the string ${\vdash}a^\ell$ starting in configurations $(0, p_i)$ and $(0, p_{i'})$. By the assumption, the automaton leaves the input string to the right in the same state $p_j$ starting in any of the two configurations. As the automaton $\mathcal{A}$ is reversible, it is possible to restore the previous configuration at each computation's step. Two considered computations start in different configurations and end in the same one, and it is possible only if the one of these computations is a prefix of other, as shown in Fig.~\ref{fig:returning-to-left-end-marker}. Hence, in a computation on ${\vdash}a^\ell$ from one of the configurations $(0, p_i)$ and $(0, p_{i'})$, the automaton $\mathcal{A}$ indeed returns at the left end-marker before leaving the string to the right.
    \end{proof}

    The following two claims can be proved in the same way.
    \begin{claim}\label{claim:irreversible-behaviour-at-left-end-markers-initial-state-case}
        If the values $\delta_{\vdash}((\lhd, i))$ and $\delta_{\vdash}(c_0)$ are both defined end equal, then the values $f^{\mathcal{A}}_{{\vdash}a^\ell}(\rhd, i)$ and $f^{\mathcal{A}}_{{\vdash}a^\ell}(\rhd, 1)$ are also defined and equal. In addition, the automaton $\mathcal{A}$ returns to the left end-marker before leaving the input string to the right in a computation on ${\vdash}a^\ell$ from one of the configurations $(0, p_i)$ and $(0, p_1)$.
    \end{claim}
    \begin{claim}\label{claim:irreversible-behaviour-at-right-end-markers}
        If the values $\delta_{\dashv}((\rhd, i))$ and $\delta_{\dashv}((\rhd, i'))$ are both defined end equal, then the values $f^{\mathcal{A}}_{a^\ell{\dashv}}(\lhd, i)$ and $f^{\mathcal{A}}_{a^\ell{\dashv}}(\lhd, i')$ are also defined and equal. In addition, the automaton $\mathcal{A}$ returns to the right end-marker before leaving the input string to the left in a computation on $a^\ell{\dashv}$ from one of the configurations $(\ell, p_i)$ and $(\ell, p_{i'})$.
    \end{claim}

    Let the set $S$ be defined:
    \begin{equation*}
        S = \set{\alpha \in N}{f^{\mathcal{A}}_{a^{\ell}}(\alpha) \not\sim \alpha}.
    \end{equation*}

    Next, let the degree of irreversibility of the constructed sDFA be proved to be at most the size of the set $S$.
     \begin{claim}\label{claim:Set-S-size-lower-bound}
        It is true, that
        \begin{equation*}
            \sum\limits_{x \in \{ a, {\vdash}, {\dashv} \}} | \Dom \delta_x | - | \Image \delta_x | \leqslant |S|.
        \end{equation*}
    \end{claim}
    \begin{proof}
        First, define
        \begin{align*}
            \delta_x^{-1}(\beta) = \set{ \alpha }{ \delta_x(\alpha) = \beta }, && \text{for each } x \in \{ a, {\vdash}, {\dashv} \}, \text{ and } \beta \in \Image \delta_x.
        \end{align*}
        As the transition function $\delta_a$ is bijective, it is true that $| \Dom \delta_a | - | \Image \delta_a | = 0$, and the degree of irreversibility can be expressed as
        \begin{multline}\label{eq:domain-image-difference}
            \sum\limits_{x \in \{ a, {\vdash}, {\dashv} \}} | \Dom \delta_x | - |\Image \delta_x |
                =
            \sum\limits_{x \in \{ {\vdash}, {\dashv} \}} \Bigg( \Big( \sum\limits_{\beta \in \Image \delta_x} | \delta_x^{-1}(\beta) | \Big) \Bigg) - | \Image \delta_x|
                = \\ =
            \sum\limits_{x \in \{ {\vdash}, {\dashv} \}} \sum\limits_{\beta \in \Image \delta_x} \left( | \delta_x^{-1}(\beta) | - 1 \right).
        \end{multline}

        Now let a set of elements from $N_{\rhd}$ corresponding to the preimage of $\delta_{\vdash}^{-1}(\beta)$ be defined for each $\beta \in \Image \delta_{\vdash}$:
        \begin{align*}
            T_{\beta} &= \set{(\rhd, i)}{\delta_{\vdash}((\lhd, i)) = \beta} \cup \set{c_0}{\delta_{\vdash}(c_0) = \beta}.
            \\
            \intertext{%
                Analogously, for each $\beta \in \Image \delta_{\dashv}$,
            }%
            T_{\beta} &= \set{(\lhd, i)}{\delta_{\dashv}((\rhd, i)) = \beta}.
        \end{align*}
        It is true that $|T_\beta| = |\delta_{\vdash}^{-1}(\beta)|$ for $\beta \in \Image \delta_{\vdash}$, and $|T_\beta| = |\delta_{\dashv}^{-1}(\beta)|$ for $\beta \in \Image \delta_{\dashv}$. Indeed, there are different elements $(\rhd, i)$ in $T_\beta$ for each $(\lhd, i) \in \delta^{-1}_{\vdash}(\beta)$, whereas $p_i \in P_-$ for every such $i$. If $c_0 \in \delta_{\vdash}^{-1}(\beta)$, then $c_0 = (\rhd, i')$ for some $i'$, whereas $p_{i'} \in P_+$, hence the element $(\rhd, i') \in T_\beta$ indeed does not coincide with any element $(\rhd, i) \in T_\beta$ for $(\lhd, i) \in \delta_{\vdash}^{-1}(\beta)$. It can be proved that $|T_\beta| = |\delta_{\dashv}^{-1}(\beta)|$ for $\beta \in \Image \delta_{\dashv}$ in the same way.
        
        Now, note that sets $T_{\beta_1}$ and $T_{\beta_2}$ have the empty intersection for $\beta_1 \neq \beta_2$. Indeed, if $\beta_1 \in \Image \delta_{\vdash}$ and $\beta_2 \in \Image \delta_{\dashv}$, then $T_{\beta_1} \subseteq N_{\rhd}$ and $T_{\beta_2} \subseteq N_{\lhd}$. Next, let $\beta_1, \beta_2 \in \Image \delta_{\vdash}$. For the sake of contradiction, suppose that $(\rhd, i)$ belongs to both sets $T_{\beta_1}$ and $T_{\beta_2}$. Note that the elements $(\rhd, i)$ and $(\lhd, i)$ cannot be states of the sDFA together, because $(\rhd, i) \in \widetilde{C}$ implies $p_i \in P_{+1}$, and $(\lhd, i) \in \widetilde{C}$ implies $p_i \in p_{-1}$, and this contradicts the sets $P_{+1}$ and $P_{-1}$ have the empty intersection. Then, as $(\rhd, i) \in T_{\beta_1}$ and $(\rhd, i) \in T_{\beta_2}$, there is the same element from preimages $\delta_{\vdash}^{-1}(\beta_1)$ and $\delta_{\vdash}^{-1}(\beta_2)$ corresponding to $(\rhd, i)$. But preimages of a single-values function have the empty intersection, thus a contradiction is obtained. The case of $\beta_1, \beta_2 \in \Image \delta_{\dashv}$ can be proved in the same way.

        By Claim~\ref{claim:irreversible-behaviour-at-left-end-markers} and Claim~\ref{claim:irreversible-behaviour-at-left-end-markers-initial-state-case}, for each $\beta \in \Image \delta_{\vdash}$, there are at least $|\delta_{\vdash}^{-1}(\beta)| - 1$ states $(\rhd, i) \in T_\beta$ of the sDFA such that the 2RFA returns to the left end-marker for the second time starting the computation on ${\vdash}a^{\ell}$ from the configuration $(0, p_i)$. Hence, for each $\beta \in \Image \delta_{\vdash}$, there are at least $|T_\beta| - 1$ elements $\alpha \in T_\beta$ such that $f^{\mathcal{A}}_{a^{\ell}}(f_{\vdash}^{\mathcal{A}}(\alpha)) \in N_{\lhd}$. Let sets of these elements be defined:
        \begin{align*}
            T'_\beta &= \set{\alpha \in T_\beta}{f^{\mathcal{A}}_{a^{\ell}}(f_{\vdash}^{\mathcal{A}}(\alpha)) \in N_{\lhd}}, &&\text{for each } \beta \in \Image \delta_{\vdash},
            \\
            T'_\beta &= \set{\alpha \in T_\beta}{f^{\mathcal{A}}_{a^{\ell}}(f_{\dashv}^{\mathcal{A}}(\alpha)) \in N_{\rhd}}, &&\text{for each } \beta \in \Image \delta_{\dashv}.
        \end{align*}

        The last step is to define sets $S_\beta$:
        \begin{align*}
            S_\beta &= \set{f_{\vdash}^{\mathcal{A}}(\alpha)}{\alpha \in T'_\beta}, &&\text{for each } \beta \in \Image \delta_{\vdash},
            \\
            S_\beta &= \set{f_{\dashv}^{\mathcal{A}}(\alpha)}{\alpha \in T'_\beta}, &&\text{for each } \beta \in \Image \delta_{\dashv}.
        \end{align*}

        Note that $|S_\beta| = |T'_\beta|$ for each $\beta$. It is, because the functions $f^{\mathcal{A}}_{\vdash}$ and $f^{\mathcal{A}}_{\dashv}$ are injective on $N_{\rhd}$ and $N_{\lhd}$ and also defined on every element from $T_{\beta}' \subseteq N_{\rhd}$ for $\beta \in \Image \delta_{\vdash}$ and on every element from $T_{\beta}' \subseteq N_{\lhd}$ for $\beta \in \Image \delta_{\dashv}$ correspondingly. The sets $S_\beta$ have the empty intersection, because such are $T'_\beta$, and because the transitions at the end-markers are reversible in the 2RFA.

        Finally, note that $f^{\mathcal{A}}_{a^{\ell}}(\alpha) \not\sim \alpha$ for each $\beta$ and for each $\alpha \in S_\beta$. Hence, the inclusion $S_\beta \subseteq S$ holds for every $\beta$. Thus, the following lower bound on the size of $S$ is obtained:
        \begin{multline*}
            |S|
                \geqslant
            \Big|\bigcup\limits_{\beta \in \Image \delta_{\vdash}} S_\beta \Big| + \Big| \bigcup\limits_{\beta \in \Image \delta_{\dashv}} S_\beta \Big|
                = \\ =
            \sum\limits_{\beta \in \Image \delta_{\vdash}} |S_\beta| + \sum\limits_{\beta \in \Image \delta_{\dashv}} |S_\beta|
                =
            \sum\limits_{\beta \in \Image \delta_{\vdash}} |T'_\beta| + \sum\limits_{\beta \in \Image \delta_{\dashv}} |T'_\beta|
                = \\ =
            \sum\limits_{\beta \in \Image \delta_{\vdash}} \left( |\delta_{\vdash}^{-1}(\beta)| - 1 \right) + \sum\limits_{\beta \in \Image \delta_{\dashv}} \left( |\delta_{\dashv}^{-1}(\beta)| - 1 \right).
        \end{multline*}
        By the equality~\eqref{eq:domain-image-difference}, the right side of the inequality above can be replaced with the degree of irreversibility of the sDFA:
        \begin{equation*}
            |S| \geqslant \sum\limits_{x \in \{ a, {\vdash}, {\dashv} \}} | \Dom \delta_x | - | \Image \delta_x |.
        \end{equation*}
        The desired bound on the size of the set $S$ is proved.
    \end{proof}
    
    Now, the goal is to prove the inequality
    \begin{equation*}
        |S| \leqslant n - m,
    \end{equation*}
    which implies the desired lower bound on the sDFA's degree of the irreversibility:
    \begin{equation*}
        \sum\limits_{x \in \{ a, {\vdash}, {\dashv} \}} | \Dom \delta_x | - | \Image \delta_x | \stackrel{Claim~\ref{claim:Set-S-size-lower-bound}}{\leqslant} |S| \leqslant n - m.
    \end{equation*}
    
    It is true that
    \begin{equation*}
        |S| = |S \cap C| + |S \setminus C|,
    \end{equation*}
    where $C$ is the set of all $f$-cycles. Note that both sets $S$ and $C$ are subsets of $M = \{ 1, \ldots, k \} \times \{ \rhd \} \cup \{ k + 1, \ldots, k + \ell \} \times \{ \lhd \}$, by Claim~\ref{claim:2RFA-f-properties}. Indeed, it is so, because $C \subseteq \Image f^{\mathcal{A}}_a$ and also $S \subseteq \Image f^{\mathcal{A}}_{\vdash} \cup \Image f^{\mathcal{A}}_{\dashv}$. Hence,
    \begin{equation*}
        S \setminus C \subseteq M \setminus C,
    \end{equation*}
    and the size of $S \setminus C$ does not exceed $n - |C|$. Thus, it is remains to prove
    \begin{equation*}
        |S \cap C| \leqslant |C| - m.
    \end{equation*}
    Indeed, this implies
    \begin{equation*}
        |S| = |S \cap C| + |S \setminus C| \leqslant |C| - m + n - |C| = n - m.
    \end{equation*}

    It is true that $|T \cap N_{\rhd}| \geqslant |T \cap N_{\lhd}|$ or $|T \cap N_{\rhd}| \leqslant |T \cap N_{\lhd}|$ for each $f$-cycle $T$. By Lemma~\ref{lemma:counting-elements-not-in-widetilde-f-cycles}, there are exactly $2|T \cap N_{\lhd}|$ or $2|T \cap N_{\rhd}|$ elements from $C \setminus \widetilde{C}$ correspondingly in $T$. Let the following set $C'$ of elements counter-directed to their cycles be defined:
    \begin{equation*}
        C' = \bigcup\limits_{\substack{T \text{ is an } f \text{-cycle},\\ |T \cap N_{\rhd}| \geqslant |T \cap N_{\lhd}|}} \left( T \cap N_{\lhd} \right) \cup \bigcup\limits_{\substack{T \text{ is an } f \text{-cycle},\\ |T \cap N_{\rhd}| < |T \cap N_{\lhd}|}} \left( T \cap N_{\rhd} \right).
    \end{equation*}

    It turns out, that the size of the set $C'$ is connected with the upper bound being proved.
    \begin{claim}\label{claim:C-prime-size}
        It is true that $|C| - m = 2|C'|$.
    \end{claim}
    \begin{proof}
        Indeed, as $\widetilde{C}$ is the set of states of the sDFA, it is true that $|\widetilde{C}| = m$, and also $\widetilde{C} \subseteq C$. Hence, this implies $|C \setminus \widetilde{C}| = |C| - m$. Next, by Lemma~\ref{lemma:counting-elements-not-in-widetilde-f-cycles}, equality $|C \setminus \widetilde{C}| = 2|C'|$ is finally obtained. 
    \end{proof}

    Next, it is sufficient to prove $|S \cap C| \leqslant 2|C'|$. Let the set $S \cap C$ be expressed as
    \begin{equation*}
        S \cap C = ( S \cap C \cap C' ) \cup ( (S \cap C ) \setminus C' ).
    \end{equation*}
    For the first set being united, it is true that $S \cap C \cap C' \subseteq C'$, hence it is size is at most $|C'|$. Next, the inequality $|(S \cap C) \setminus C'| \leqslant |C'|$ is proved. Note that as $\alpha \in S \cap C$, exactly one element, either $\alpha$ or $f_{a^\ell}^{\mathcal{A}}(\alpha)$, is in $C'$. It is so, because both elements $\alpha$ and $f_{a^\ell}^{\mathcal{A}}(\alpha)$ are in $C$, hence belong to the same $f$-cycle. But $\alpha \not\sim f_{a^\ell}^{\mathcal{A}}(\alpha)$, by the definition of $S$, hence if $\alpha \in (S \cap C) \setminus C'$, then $\alpha \notin C'$ and the element $f_{a^\ell}^{\mathcal{A}}(\alpha)$ must be in $C'$. Overall, the function $f^{\mathcal{A}}_{a^\ell}$ maps the set $(S \cap C) \setminus C'$ to the set $C'$. By Claim~\ref{claim:2RFA-f-properties}, the function $f^{\mathcal{A}}_{a^\ell}$ is injective, hence $|(S \cap C) \setminus C'| \leqslant |C'|$. Thus,
    \begin{equation*}
        |S| = \overbrace{|S \cap C|}^{\leqslant 2|C'|} + \overbrace{|S \setminus C|}^{\leqslant n - |C|} \leqslant \overbrace{2|C'|}^{= |C| - m} + n - |C| = |C| - m + n - |C| = n - m.
    \end{equation*}
    The desired bound on the set of $S$ is proved.
\end{proof}

The obtained transformation of 2RFA to sDFA helps to investigate a lower bound on the state complexity of the MRFA to 2RFA transformation. Estimating the size of a sweeping automaton with a bijective transition function much easier than analysing a 2RFA.

\section{Lower bound on the MRFA to 2RFA transformation}\label{section:lower-bound}
The lower bound $\frac{7}{6}n - O(n^{0.525})$ on the state complexity of the MRFA to 2RFA transformation is provided for the unary case. The following definitions are needed in the proofs of the results in this section.
\begin{definition}
    A cycle of a unary sDFA is a set of states $q_0$, $q_1$, \ldots $q_{k - 1}$ such that, for every $i \in \{ 0, \ldots, k - 2 \}$, the equality $\delta_a(q_i) = q_{i + 1}$ holds, and $\delta_a(q_{k - 1}) = q_0$. The length of a cycle is the number of states in it.
\end{definition}

In a main theorem of this section, it is necessary to consider cycles of an sDFA which lengths are divided by the length of one of an MRFA's cycles. For this, let all strings be separated into equivalence classes.
\begin{definition}\label{def:s_r_1_dots_r_k}
    Let some sDFA have the bijective transition function $\delta_a$ by the alphabet symbol. Let $\ell$ be defined as the least common multiple of the lengths of all the sDFA's cycles. Let $\ell = p_1^{\alpha_1} p_2^{\alpha_2} \cdot \ldots \cdot p_k^{\alpha_k}$ be the factorization of $\ell$, and $\alpha_i \geqslant 1$ for each $i$. For each tuple of residuals $r_1$, \ldots, $r_k$ modulo $p_1^{\alpha_1}$, \ldots, $p_k^{\alpha_k}$ respectively, define the equivalence class $S_{r_1, \ldots, r_k}$ of unary strings as follows:
    \begin{equation*}
        s \in S_{r_1, \ldots, r_k} \Longleftrightarrow \forall 0 \leqslant i < k: \: |s| \equiv r_i \pmod {p_i^{\alpha_i}}.
    \end{equation*}
    The following equivalence relation split the set of all unary strings into the classes $S_{r_1, \ldots, r_k}$:
    \begin{equation*}
        u \equiv v \Longleftrightarrow
        |u| \equiv |v| \pmod \ell.
    \end{equation*}
\end{definition}

The next lemma shows that an sDFA's behaviour is similar for all strings from the same equivalence class $S_{r_1, \ldots, r_k}$.
\begin{lemma}\label{lemma:s_r_1_dots_r_k_the_same_computation}
    Let a tuple of primes $p_1$, \ldots, $p_k$ be fixed along with residuals $r_1$, \ldots, $r_k$ modulo corresponding numbers. Let $u, v \in S_{r_1, \ldots, r_k}$. Then, if an sDFA comes in a state $q$ after a transition at the left end-marker, then it finishes in the same state $p$ at the right end-marker after reading strings $u$ and $v$ to the right starting in the configuration $(q, 1)$. Similarly, if an sDFA comes in a state $q'$ after a transition at the right end-marker, then the automaton comes in the same state at the left end-marker after reading strings $u$ and $v$ from right to left.
\end{lemma}
\begin{proof}
    As the function $\delta_a$ is bijective, the state $q$ belongs to some cycle of the sDFA of length $m$. Note that the lengths of the strings $u$ and $v$ have the same residuals modulo $m$ as they have the same residuals modulo the least common multiple of the lengths of all the sDFA's cycles, by Definition~\ref{def:s_r_1_dots_r_k}. Hence, the sDFA finishes reading the strings $u$ and $v$ in the same state at the end-marker without leaving the cycle of the length $m$.
\end{proof}

Thus, the following useful corollaries are obtained.
\begin{corollary}\label{corollary:s_r_1_dots_r_k_the_same_computation_result}
    Consider the partition of unary strings into equivalence classes $S_{r_1, \ldots, r_k}$ for some sDFA $\mathcal{A}$. Then, it is true that $s_1 \in L(\mathcal{A}) \Leftrightarrow s_2 \in L(\mathcal{A})$ for every $s_1, s_2 \in S_{r_1, \ldots, r_k}$.
\end{corollary}
\begin{proof}
    By Lemma~\ref{lemma:s_r_1_dots_r_k_the_same_computation}, the automaton $\mathcal{A}$ visits the same sequence of states at the end-markers in computations on both strings $s_1$ and $s_2$. Hence, the outcomes of the computations are also the same for both strings $s_1$, $s_2$.
\end{proof}

\begin{corollary}\label{corollary:s_r_1_dots_r_k_with_arbitrary_r_i_the_same_computation_result}
    Consider the partition of unary strings into equivalence classes $S_{r_1, \ldots, r_k}$ for some sDFA $\mathcal{A}$. Let the computation of the sDFA on some string $s \in S_{r_1, \ldots, r_k}$ do not come to cycles divided by $p_i$. Then, it is true that $s_1 \in L(\mathcal{A}) \Leftrightarrow s_2 \in L(\mathcal{A})$ for every $s_1, s_2 \in \bigcup_{r}S_{r_1, \ldots, r_{i - 1}, r, r_{i + 1}, \ldots, r_k}$.
\end{corollary}

The proof of the following result relies on the Cauchy--Davenport theorem from additive combinatorics.
\begin{theorem}[Cauchy and Davenport~\cite{Davenport}]\label{theorem:Cauchy-Davenport}
    Let $A, B \subseteq \mathbb{Z}_p$ for some prime number $p$, and $A, B \neq \varnothing$. Define
    \begin{equation*}
        A + B = \set{ (a + b) \bmod p}{a \in A, b \in B}.
    \end{equation*}
    Then
    \begin{equation*}
        |A + B| \geqslant \min(|A| + |B| - 1, p).
    \end{equation*}
\end{theorem}

In the following theorem, a lower bound on the transformation of unary MRFA to unary 2RFA is stated. Only MRFA with exactly two cycles of prime lengths $p_1$ and $p_2$ are considered in the proof. It can be shown that if one of the numbers $p_1$ and $p_2$ is too small, then the MRFA can be simulated by a 2RFA with just $p_1 + p_2 + \min(\{ p_1, p_2 \})$ states. This case prevent proving a lower bound of the order $\frac{7}{6}n - o(n)$, and to avoid this, the numbers $p_1$ and $p_2$ are required to differ by a factor of at most two.
\begin{lemma}\label{lemma:MRFA-to-2RFA-lower-bound-two-cycles-case}
    Let $n = p_1 + p_2$, where $p_1$ and $p_2$ are distinct odd prime numbers, and $1 < \frac{\max(p_1, p_2)}{\min(p_1, p_2)} < 2$. Then there exists a unary MRFA with $n$ states, for which every unary 2RFA recognizing the same language must have at least $2n - \frac{5}{2}\min(p_1, p_2) - \frac{1}{2}$ states.
\end{lemma}
\begin{proof}
    First, an MRFA $\mathcal{A}$ with $n = p_1 + p_2$ states is constructed. It consists of two cycles of lengths $p_1$ and $p_2$, where $p_2 > p_1$. Each cycle has one initial state, at least one accepting state and at least one rejecting state. The following notation will be useful throughout the proof. Let $A_1$ be the set of residuals modulo $p_1$ accepted by the MRFA in the cycle of length $p_1$, and let $A_2$ be the set of residuals modulo $p_2$ accepted by the MRFA in the cycle of length $p_2$. The sets $A_1$ and $A_2$ will be left unspecified, and only their sizes that are the numbers of accepting states of the MRFA in the two cycles are matter. It is also convenient to introduce notation for the numbers of rejecting states.
    \begin{align*}
        |A_1| &= \text{acc}_1
        \\
        |A_2| &= \text{acc}_2
        \\
        p_1 - |A_1| &= \text{rej}_1
        \\
        p_2 - |A_2| &= \text{rej}_2
    \end{align*}
    The next equivalences are true for the sets $A_1$ and $A_2$:
    \begin{align*}
        r_1 \in A_1 &\Longleftrightarrow \text{for each } k \in \{ 0, \ldots, p_2 - 1 \} \:\: a^{r_1 + kp_1} \in L(\mathcal{A}),
        \\
        r_2 \in A_2 &\Longleftrightarrow \text{for each } k \in \{ 0, \ldots, p_1 - 1 \} \:\: a^{r_2 + kp_2} \in L(\mathcal{A}),
        \\
        a^x \in L(\mathcal{A}) &\Longleftrightarrow x \bmod{p_1} \in A_1 \text{ or } x \bmod{p_2} \in A_2.
    \end{align*}

    Consider a 2RFA with the minimum number of states recognizing the same language as $\mathcal{A}$. By Lemma~\ref{lemma:unary-2RFA-to-unary-sDFA}, this 2RFA with $m$ states can be transformed into an sDFA $\mathcal{B}$ with the set of states $Q = Q_{+1} \cup Q_{-1}$ and the transition function $\delta$ such that
    \begin{equation*}
        m \geqslant |Q| + \sum\limits_{x \in \{ a, {\vdash}, {\dashv} \}} |\Dom \delta_x | - | \Image \delta_x |,
    \end{equation*}
    and the 2RFA and the sDFA agree on all strings of length at least $\ell$, where $\ell$ satisfies $0 \leqslant \ell \leqslant m$.

    The goal of the proof is to show the following inequality:
    \begin{equation*}
        m \geqslant 2n - \frac{5}{2}p_1 - \frac{1}{2}
    \end{equation*}
    that is the lower bound on the 2RFA's set's of states size.
    The proof of the bound requires the inequality $\frac{1}{3}n < p_1$, which follows from the fact that $\frac{p_2}{p_1} < 2$. First, determine the lengths of the cycles in the sDFA.
    \begin{claim}\label{claim:sDFA_has_cycles_divided_by_all_primes}
        There are a cycle of length divided by $p_1$ and a cycle of length divided by $p_2$ in the sDFA $\mathcal{B}$.
    \end{claim}
    \begin{proof}
        For the sake of contradiction, suppose that there are no cycles of length divided by $p_2$ in the sDFA. Fix residuals $r_1 \notin A_1$, $r_2 \notin A_2$ and $r_2' \in A_2$. Let $\ell'$ be the least common multiple of the lengths of all cycles in the sDFA. It is true that $\ell'$ and $p_2$ are relatively prime. Consider the equivalence classes $S_{r_1, \ldots, r_k}$ for the sDFA, as described in Definition~\ref{def:s_r_1_dots_r_k}. There are $\ell'$ such classes, and the lengths of all strings in each class have the same residual modulo $\ell'$. Since $\ell'$ and $p_2$ are relatively prime, the lengths of strings in any fixed class attain all possible residuals modulo $p_2$. Moreover, for each residual modulo $p_2$, there are infinitely many such strings in the class. Consider the class $S = S_{r_1, 0, \ldots, 0}$, where the first index of the subscript is the residual corresponding to the modulus $p_1^{\alpha_1}$ (if $\ell'$ is not divisible by $p_1$ either, take $S = S_{0, \ldots, 0}$). In this class, two strings $u$ and $v$ can be chosen such that
        \begin{equation*}
            \begin{cases}
            |u| &\equiv r_1 \pmod p_1,
            \\
            |u| &\equiv r_2 \pmod p_2,
            \\
            |u| &\geqslant \ell,
            \end{cases}
            \qquad\qquad
            \begin{cases}
            |v| &\equiv r_1 \pmod p_1,
            \\
            |v| &\equiv r_2' \pmod p_2,
            \\
            |v| &\geqslant \ell.
            \end{cases}
        \end{equation*}
        It is true that $u \notin L(\mathcal{A})$ and $v \in L(\mathcal{A})$. As the lengths of both strings are at least $\ell$, the outcomes of the sDFA's computations on these strings are the same as in the MRFA. This implies $u \notin L(\mathcal{B})$ and $v \in L(\mathcal{B})$. But the sDFA's computations on the strings $u$ and $v$ are either both rejecting or both accepting, by Corollary~\ref{corollary:s_r_1_dots_r_k_the_same_computation_result}, as strings $u$ and $v$ are from the same equivalence class $S$.
    \end{proof}

    \begin{claim}\label{claim:exact_sDFA_cycles_length}
        If there is
        \begin{itemize}
            \item a cycle of length divided by $cp_1$ for $c \geqslant 2$
            \item or a cycle of length divided by $cp_2$ for $c \geqslant 2$
            \item or two cycles of lengths equal to $p_1$
            \item or two cycles of lengths equal to $p_2$
        \end{itemize}
        in the sDFA, then
        \begin{equation*}
            m \geqslant 2n - \frac{5}{2}p_1 - \frac{1}{2}.
        \end{equation*}
    \end{claim}
    \begin{proof}
        By Claim~\ref{claim:sDFA_has_cycles_divided_by_all_primes}, there are a cycle of length divided by $p_1$ and a cycle of length divided by $p_2$. Suppose, that one of them has the length divided by $cp_1$ or by $cp_2$ for $c \geqslant 2$, or there is third cycle of length divided by $p_1$ or by $p_2$. Then, the number of the sDFA's states can be bounded as
        \begin{equation*}
            p_1 + p_2 + p_i \geqslant n + p_1.
        \end{equation*}
        Next, the inequality $n + p_1 \geqslant 2n - \frac{5}{2}p_1 - \frac{1}{2}$ is proved:
        \begin{align*}
            n + p_1 &\geqslant 2n - \frac{5}{2}p_1 - \frac{1}{2},
            \\
            \intertext{%
                collecting like terms yields
            }%
            \frac{7}{2}p_1 &\geqslant n - \frac{1}{2}.
        \end{align*}
        As $p_1 > \frac{1}{3}n$, it is true that $\frac{7}{2}p_1 > \frac{7}{6}n > n - \frac{1}{2}$, and the desired inequality indeed holds.
    \end{proof}

    It remains to prove the lower bound for the case where the sDFA $\mathcal{B}$ has exactly one cycle of length $p_1$ and exactly one cycle of length $p_2$, and the length of every other cycle is relatively prime to both $p_1$ and $p_2$. All other cases have been considered in Claim~\ref{claim:sDFA_has_cycles_divided_by_all_primes} and Claim~\ref{claim:exact_sDFA_cycles_length}. Consider the equivalence classes $S_{r_1, \ldots, r_k}$ introduced in Definition~\ref{def:s_r_1_dots_r_k} for the sDFA $\mathcal{B}$. For each equivalence class $S_{r_1, r_2, 0, \ldots, 0}$, where $r_1$ and $r_2$ are arbitrary residuals modulo $p_1$ and $p_2$ respectively, choose a string $s_{r_1, r_2} \in S_{r_1, r_2, 0, \ldots, 0}$. Since each of the equivalence classes is infinite, the string $s_{r_1, r_2}$ can always be chosen to be of length at least $\ell$. By the restriction on the lengths of the strings $s_{r_1, r_2}$ and the definition of the sets $A_1$ and $A_2$ of residuals accepted by the MRFA in its two cycles, it follows that
    \begin{equation}\label{eq:sDFA_acceptance_condition}
        s_{r_1, r_2} \in L(\mathcal{B}) \Longleftrightarrow s_{r_1, r_2} \in L(\mathcal{A}) \Longleftrightarrow r_1 \in A_1 \text{ or } r_2 \in A_2.
    \end{equation}
    
     Let two cycles in the sDFA $\mathcal{B}$ of lengths $p_1$ and $p_2$ be denoted as $C_1$ and $C_2$ respectively. It will be proved that the order of visiting cycles for the first time is fixed in the sDFA for every input string $s_{r_1, r_2}$. A cycle is considered visited if the automaton comes in some of the cycle's state immediately after a transition at the end-marker. Furthermore, the sDFA may visit each cycle several times during its computation, but the claims below concern only the first visit to each cycle.
    \begin{claim}\label{claim:fixed_cycles_order}
        The automaton $\mathcal{B}$ either visits the cycle $C_1$ before the cycle $C_2$ or comes to the cycle $C_2$ before the cycle $C_1$ in its computation on every input string $s_{r_1, r_2}$. Furthermore, the state in which the sDFA comes to one of the cycles $C_1$ and $C_2$ for the first time is the same for all strings $s_{r_1, r_2}$.
    \end{claim}
    \begin{proof}
        Fix a string $s_{r_1, r_2} \notin L(\mathcal{B})$. For the sake of contradiction, suppose that the automaton does not visit the cycle $C_1$ or the cycle $C_2$ in the computation on the string. Without loss of generality, let this cycle be $C_1$. Then, by Corollary~\ref{corollary:s_r_1_dots_r_k_with_arbitrary_r_i_the_same_computation_result}, the outcomes of the sDFA's computations on strings $s_{r_1, r}$ are the same for each $r$ satisfying $0 \leqslant r < p_2$. Hence, the automaton $\mathcal{B}$ rejects each string $s_{r_1, r}$. But a string $s_{r_1, r_2}$ must be accepted by the sDFA for any residual $r_2 \in A_2$, by condition~\eqref{eq:sDFA_acceptance_condition}, a contradiction.
        
        It follows that, in its computation on any string $s_{r_1, r_2} \notin L(\mathcal{B})$, the automaton visits both cycles $C_1$ and $C_2$. Assume, without loss of generality, that on one such string the sDFA comes to the cycle $C_1$ before the cycle $C_2$. Fix another unary string $s_{r_1', r_2'}$. Note that the cycle $C_1$ is visited before the cycle $C_2$ in the computations on both strings $s_{r_1, r_2}$ and $s_{r_1', r_2'}$, by Lemma~\ref{lemma:s_r_1_dots_r_k_the_same_computation}. Furthermore, the state in which the automaton comes to $C_1$ for the first time is the same for $s_{r_1, r_2}$ and $s_{r_1', r_2'}$. This completes the proof of the claim.
    \end{proof}

    Let a couple more claims be proved.
    \begin{claim}\label{claim:reject_only_from_C_2}
        Let the sDFA visit the cycle $C_1$ before cycle $C_2$ in the computations on all input strings $s_{r_1, r_2}$. Then, in the computation on any string $s_{r_1, r_2} \notin L(\mathcal{B})$, the automaton visits $C_2$ at some moment and then rejects the input string without visiting $C_1$. That is, the last of two cycles $C_1$ and $C_2$ visited by the sDFA before rejecting is $C_2$.
    \end{claim}
    \begin{proof}
        First, note that the automaton comes in a state $q \in C_1$ after a transition at an end-marker in the computation on any string $s_{r_1', r_2'}$, by Claim~\ref{claim:fixed_cycles_order}. For the sake of contradiction, suppose that in the computation on some string $s_{r_1, r_2} \notin L(\mathcal{B})$, the automaton makes a transition from a state $p \in C_1$ at an end-marker and then rejects the string without visiting $C_2$. Now, fix a residual $r_1^*$ modulo $p_1$ equal to the number of symbols $a$ by reading which the sDFA comes to a state $p$ starting from $q$. This residual equals to the distance from $q$ to $p$ in the cycle. Overall, in the computation on a string $s_{r_1^*, r}$ for any $r$ satisfying $0 \leqslant r < p_2$, the sDFA first comes in $q \in C_1$ at an end-marker, then reads the string and comes to the state $p$. By Lemma~\ref{lemma:s_r_1_dots_r_k_the_same_computation}, the automaton does not visit any of cycles $C_1$ and $C_2$ and makes the same transitions at the end-markers in the computations on both strings $s_{r_1, r_2}$ and $s_{r_1^*, r}$ since the transition at an end-marker from the state $p$. Therefore, the string $s_{r_1^*, r}$ is rejected along with $s_{r_1, r_2}$. As $r$ is an arbitrary residual modulo $p_2$, a contradiction is obtained, because $s_{r_1^*, r}$ is in the language of $\mathcal{B}$ for any $r \in A_2$.
    \end{proof}

    \begin{claim}\label{claim:dont_leave_cycle_to_accept}
        Let the sDFA visit the cycle $C_1$ before the cycle $C_2$ in the computations on all input strings $s_{r_1, r_2}$. Fix $r_1' \in A_1$. Then the automaton does not visit the cycle $C_2$ in the computation on a string $s_{r_1', r}$ for every $r$ satisfying $0 \leqslant r < p_2$.
    \end{claim}
    \begin{proof}
        For the sake of contradiction, suppose that the automaton $\mathcal{B}$ visits the cycle $C_2$ for the first time in a state $q \in C_2$ on a string $s_{r_1', r}$ for some $r$. By Lemma~\ref{lemma:s_r_1_dots_r_k_the_same_computation}, the sDFA first enters the cycle $C_2$ in the state $q \in C_2$ on a string $s_{r_1', r'}$ for every $r'$. Now consider an arbitrary string $s_{r_1, r_2}$ not in the language of the automaton $\mathcal{B}$. By Claim~\ref{claim:reject_only_from_C_2}, at some point in its computation on $s_{r_1, r_2}$, the sDFA leaves the cycle $C_2$ and rejects the string without revisiting either $C_1$ or $C_2$. Let $p \in C_2$ be the state in which the automaton $\mathcal{B}$ leaves the cycle $C_2$ at this point. Now define the residual $r_2^*$ modulo $p_2$ as the number of symbols $a$ that the sDFA must read starting in the state $q$ to reach the state $p$, that is, the distance from $q$ to $p$ along the cycle of the sDFA. It follows that, on the string $s_{r_1', r_2^*}$, the automaton $\mathcal{B}$ enters the cycle $C_2$ for the first and last time in the state $q$ by making a transition at an end-marker, then reads the string $s_{r_1', r_2^*}$ and comes to the state $p$. After making the transition from $p$ at an end-marker, the automaton never revisits either $C_1$ or $C_2$ in its computations on $s_{r_1', r_2^*}$ and $s_{r_1, r_2}$ and makes the same transitions at the end-markers in both computations. This can be proved by induction using Lemma~\ref{lemma:s_r_1_dots_r_k_the_same_computation}. Hence, the sDFA rejects $s_{r_1', r_2^*}$ just as it rejects $s_{r_1, r_2}$. A contradiction, because $r_1' \in A_1$, and thus, $s_{r_1', r_2^*}$ belongs to the language recognized by the automaton $\mathcal{B}$.
    \end{proof}
    
    To bound the numbers of states of the 2RFA and the sDFA, the transitions of the sDFA at the end-markers are counted. First, an auxiliary claim is proved.
    \begin{claim}\label{claim:Dom-lower-bound}
        If the sDFA visits the cycle $C_1$ before the cycle $C_2$ in the computations on every input string $s_{r_1, r_2}$, then there are at least $\text{rej}_1$ transitions at the end-markers defined on states from $C_1$. That is
        \begin{equation*}
            \left| \Dom \left( \restr{\delta}{C_1 \times \{ {\vdash}, {\dashv} \}} \right) \right| \geqslant \text{rej}_1.
        \end{equation*}
        Analogously, if the sDFA visits the cycle $C_2$ before the cycle $C_1$ on every input string, then
        \begin{equation*}
            \left| \Dom \left( \restr{\delta}{C_2 \times \{ {\vdash}, {\dashv} \}} \right) \right| \geqslant \text{rej}_2.
        \end{equation*}
    \end{claim}
    \begin{proof}
        In the case of the automaton $\mathcal{B}$ visits $C_1$ first, fix a residual $r_2 \in A_2$. For every $r \notin A_1$, the automaton $\mathcal{B}$ reads a string $s_{r, r_2}$ and comes in some state $q_r \in C_1$ at an end-marker. The automaton cannot reject the string, because all strings $s_{r, r_2}$ are in its language, by condition~\eqref{eq:sDFA_acceptance_condition}. Hence, it is forced to make a transition at an end-marker. Overall, such a transition must be defined for all residuals $r_1 \notin A_1$ rejected by the MRFA in the cycle of the length $p_1$. From this, the desired lower bound is obtained:
        \begin{equation*}
            \left| \Dom \left( \restr{\delta}{C_1 \times \{ {\vdash}, {\dashv} \}} \right) \right| \geqslant p_1 - |A_1| =\text{rej}_1.
        \end{equation*}
        
        The case of the sDFA visits the cycle $C_2$ before the cycle $C_1$ is handled similarly.
    \end{proof}
    
    The two cycles may have either the same direction or opposite directions. These two cases are considered in the following claims.
    
    \begin{claim}\label{claim:both-cycles-have-the-same-direction}
        Suppose that the cycles $C_1$ and $C_2$ have the same direction. Then the 2RFA must have at least
        \begin{equation*}
            n + \min ( \text{rej}_1, \text{rej}_2 )
        \end{equation*}
        states.
    \end{claim}
    \begin{proof}
        First, consider the case of the sDFA visits the cycle $C_1$ before the cycle $C_2$ on every input string. Suppose that the transitions from $C_1$ at the end-markers lead to $k$ distinct states, that is, $\left| \Image \left( \restr{\delta}{C_1 \times \{ {\vdash}, {\dashv} \}} \right) \right| = k$. These states cannot be in $C_1 \cup C_2$, because their direction is not equal to the cycles' direction. By Claim~\ref{claim:Dom-lower-bound}, it is true that $\left| \Dom \left( \restr{\delta}{C_1 \times \{ {\vdash}, {\dashv} \}} \right) \right| \geqslant \text{rej}_1$. It implies
        \begin{equation*}
            \left| \Dom \left( \restr{\delta}{C_1 \times \{ {\vdash}, {\dashv} \}} \right) \right| - \left| \Image \left( \restr{\delta}{C_1 \times \{ {\vdash}, {\dashv} \}} \right) \right| \geqslant \text{rej}_1 - k.
        \end{equation*}
        And as $C_1 \times \{ {\vdash}, {\dashv} \} \subseteq C \times \{ {\vdash}, {\dashv} \}$ and 
        \begin{equation*}
            \left| \Dom \left( \restr{\delta}{C \times \{ {\vdash}, {\dashv} \}} \right) \right| - \left| \Dom \left( \restr{\delta}{C_1 \times \{ {\vdash}, {\dashv} \}} \right) \right|
                \geqslant
            \left| \Image \left( \restr{\delta}{C \times \{ {\vdash}, {\dashv} \}} \right) \right| - \left| \Image \left( \restr{\delta}{C_1 \times \{ {\vdash}, {\dashv} \}} \right) \right|,
        \end{equation*}
        it is true that
        \begin{multline*}
            \left| \Dom \left( \restr{\delta}{C \times \{ {\vdash}, {\dashv} \}} \right) \right| - \left| \Image \left( \restr{\delta}{C \times \{ {\vdash}, {\dashv} \}} \right) \right|
                \geqslant \\ \geqslant
            \left| \Dom \left( \restr{\delta}{C_1 \times \{ {\vdash}, {\dashv} \}} \right) \right| - \left| \Image \left( \restr{\delta}{C_1 \times \{ {\vdash}, {\dashv} \}} \right) \right|
                \geqslant
            \text{rej}_1 - k.
        \end{multline*}
        Note that for every $X$, for every partial function $f \colon X \to X$ and for every subsets $Y, Z \subseteq X$, the following equalities hold:
        \begin{align*}
            \Dom \restr{f}{Y \cup Z} &= \Dom \restr{f}{Y} \cup \Dom \restr{f}{Z},
            \\
            \Image \restr{f}{Y \cup Z} &= \Image \restr{f}{Y} \cup \Image \restr{f}{Z}.
        \end{align*}
        Let $X = C \times \{ a, {\vdash}, {\dashv} \}$, $Y = C \times \{ {\vdash} \}$ and $Z = C \times \{ {\dashv} \}$, and take $\delta$ as the function $f$. Then
        \begin{align*}
            \Dom \restr{\delta}{C \times \{ {\vdash}, {\dashv} \}} &= \Dom \restr{\delta}{C \times \{ {\vdash} \}} \cup \Dom \restr{\delta}{C \times \{ {\dashv} \}},
            \\
            \Image \restr{\delta}{C \times \{ {\vdash}, {\dashv} \}} &= \Image \restr{\delta}{C \times \{ {\vdash} \}} \cup \Image \restr{\delta}{C \times \{ {\dashv} \}}.
        \end{align*}
        As $\Image \restr{\delta}{C \times \{ {\vdash} \}} \subseteq Q_{+1}$ and $\Image \restr{\delta}{C \times \{ {\dashv} \}} \subseteq Q_{-1}$, these images have the empty intersection. Thus,
        \begin{align*}
            \left| \Dom \restr{\delta}{C \times \{ {\vdash}, {\dashv} \}} \right| &\leqslant \left| \Dom \restr{\delta}{C \times \{ {\vdash} \}} \right| + \left| \Dom \restr{\delta}{C \times \{ {\dashv} \}} \right|,
            \\
            \left| \Image \restr{\delta}{C \times \{ {\vdash}, {\dashv} \}} \right| &= \left| \Image \restr{\delta}{C \times \{ {\vdash} \}} \right| + \left| \Image \restr{\delta}{C \times \{ {\dashv} \}} \right|.
        \end{align*}
        The equalities $\Dom \restr{\delta}{C \times \{ {\vdash} \}} = \left( \Dom \delta_{\vdash} \right) \times \{ {\vdash} \}$ and $\Image \restr{\delta}{C \times \{ {\vdash} \}} = \left( \Image \delta_{\vdash} \right) \times \{ +1 \}$ hold along with analogous equalities for the transition function at the right end-marker. Therefore, the sizes of the corresponding sets are equal, and
        \begin{align*}
            \left| \Dom \restr{\delta}{C \times \{ {\vdash}, {\dashv} \}} \right| &\leqslant \left| \Dom \delta_{\vdash} \right| + \left| \Dom \delta_{\dashv} \right|,
            \\
            \left| \Image \restr{\delta}{C \times \{ {\vdash}, {\dashv} \}} \right| &= \left| \Image \delta_{\vdash} \right| + \left| \Image \delta_{\dashv} \right|.
        \end{align*}
        Overall, the following inequalities hold:
        \begin{equation*}
            \sum\limits_{x \in \{ {\vdash}, {\dashv}\}} | \Dom \delta_x | - | \Image \delta_x |
                \geqslant
            \left| \Dom \left( \restr{\delta}{C \times \{ {\vdash}, {\dashv} \}} \right) \right| - \left| \Image \left( \restr{\delta}{C \times \{ {\vdash}, {\dashv} \}} \right) \right|
                \geqslant
            \text{rej}_1 - k.
        \end{equation*}
        This yields the following bound on the number of states of the 2RFA:
        \begin{equation*}
            m \geqslant |Q| + \sum\limits_{x \in \{ a, {\vdash}, {\dashv} \}} |\Dom \delta_x| - |\Image \delta_x | \geqslant n + k + \text{rej}_1 - k = n + \text{rej}_1.
        \end{equation*}
        
        The case where the automaton $\mathcal{B}$ visits the cycle $C_2$ first in its computation on every string $s_{r_1, r_2}$ is handled similarly. This yields the desired lower bound on the number of states of the 2RFA: $n + \min ( \text{rej}_1, \text{rej}_2 )$.
    \end{proof}

    Next, the transitions of the sDFA at the end-markers will be counted. For this, the sDFA will be proved to be able neither to accept nor to reject in some states. Assume that $C_1 \subseteq Q_{+1}$ and $C_2 \subseteq Q_{-1}$. Thus, states in $Q_{+1}$ have outgoing transitions only on $a$ and at the right end-marker, whereas states in $Q_{-1}$ have outgoing transitions only on $a$ and at the left end-marker. The lower bound will be proved for sDFA with two-sided acceptance, which means, in particular, that the automaton may accept in either $C_1$ or $C_2$. Since such an sDFA can always be transformed into a classical sDFA with at least as many states, the resulting lower bound also holds for the original sDFA. It is important to obtain a lower bound on the number of irreversible transitions at the end-markers to estimate the complexity of the MRFA to 2RFA transformation. Next, only transitions of the sDFA made after reading an input string in a cycle and stopping in some state in which the automaton can neither reject nor accept will be counted. Thus, the number of transitions at the end-markers taken into account in this way does not exceed the actual number of such transitions in the sDFA with two-sided acceptance. Hence, the assumptions that $C_1 \subseteq Q_{+1}$ and $C_2 \subseteq Q_{-1}$ entail no loss of generality.
    
    Let $\text{dom}_{C_1}$ and $\text{dom}_{C_2}$ be the numbers of transitions from $C_1$ at the right end-marker and from $C_2$ at the left end-marker respectively. Let $\text{im}_{C_1}$ and $\text{im}_{C_2}$ be the numbers of states in $C_1$ and $C_2$ respectively to which at least one transition at the left or right end-marker leads. Denote the sets of states $Q_{+1} \setminus C_1$ and $Q_{-1} \setminus C_2$ of the sDFA by $R_1$ and $R_2$ respectively. Similarly, let $\text{dom}_{R_1}$ and $\text{dom}_{R_2}$ denote the total numbers of transitions from states in $R_1$ at the right end-marker and from states in $R_2$ at the left end-marker respectively.
    \begin{align*}
        R_1 &= Q_{+1} \setminus C_1,
        \\
        R_2 &= Q_{-1} \setminus C_2,
        \\
        \text{dom}_{S} &= | \Dom \delta_{\dashv} \cap S |, && S \in \{ C_1, R_1 \},
        \\
        \text{dom}_{T} &= | \Dom \delta_{\vdash} \cap T |, && T \in \{ C_2, R_2 \}.
    \end{align*}
    Note that as the transitions of the sDFA by the symbol $a$ are bijective, it is true that
    \begin{equation*}
        \sum\limits_{x \in \{ a, {\vdash}, {\dashv} \}} | \Dom \delta_x | - | \Image \delta_x | = |\Dom \delta_{\vdash}| - |\Image \delta_{\vdash}| + |\Dom \delta_{\dashv}| - |\Image \delta_{\dashv}|,
    \end{equation*}
    and, by Lemma~\ref{lemma:unary-2RFA-to-unary-sDFA}, the bound on the number of states $m$ of the considered 2RFA can be written as
    \begin{equation*}
        m \geqslant |Q| + |\Dom \delta_{\vdash}| - |\Image \delta_{\vdash}| + |\Dom \delta_{\dashv}| - |\Image \delta_{\dashv}|.
    \end{equation*}
    Let $|Q|$ be expressed through $n = |C_1| + |C_2|$, $R_1$, $R_2$:
    \begin{equation*}
        m \geqslant n + |R_1| + |R_2| + |\Dom \delta_{\vdash}| - |\Image \delta_{\vdash}| + |\Dom \delta_{\dashv}| - |\Image \delta_{\dashv}|.
    \end{equation*}
    
    Using this bound, consider the two remaining ways in which the sDFA can process the input string in its cycles $C_1$ and $C_2$.
    \begin{claim}\label{claim:cycles-have-different-directions-small-first}
        Suppose that the cycles $C_1$ and $C_2$ have opposite directions and that the sDFA visits $C_1$ before $C_2$ in its computation on every string. Then the 2RFA has at least
        \begin{equation*}
            n + \min \{ \text{rej}_1 - \text{acc}_2, \text{acc}_2 - \text{acc}_1 - 1, p_2 - p_1 \}
        \end{equation*}
        states.
    \end{claim}
    \begin{proof}
        Let $\text{im}$ be the number of states in $C_2$ to which there is a transition at the right end-marker from some state in $C_1$. That is,
        \begin{equation*}
            \text{im} = \left| \Image \left( \restr{\delta_{\dashv}}{C_1} \right) \cap C_2 \right|.
        \end{equation*}
        Now consider two cases depending on the value of $\text{im}$.
        \begin{itemize}
            \item Let $\text{im} \leqslant \text{acc}_2$. It is possible to estimate $| \Image \delta_{\dashv} |$ as $\left| \Image \left( \restr{\delta_{\dashv}}{C_1} \right) \right| + \left| \Image \left( \restr{\delta_{\dashv}}{R_1} \right) \right|$. The size $\left| \Image \left( \restr{\delta_{\dashv}}{C_1} \right) \right|$ is at most $\text{im} + |R_2|$, since transitions at the right end-marker can lead only to states in $C_2$ or $R_2$. There is also an upper bound on $\left| \Image \left( \restr{\delta_{\dashv}}{R_1} \right) \right|$ of $|R_1|$. Thus,
            \begin{align*}
                | \Dom \delta_{\dashv}| &\stackrel{Claim~\ref{claim:Dom-lower-bound}}{\geqslant} \text{rej}_1,
                \\
                | \Image \delta_{\dashv} | &\leqslant \text{im} + |R_2| + |R_1| \leqslant \text{acc}_2 + |R_2| + |R_1|.
            \end{align*}
            And the lower bound is proved:
            \begin{multline*}
                m \geqslant n + |R_1| + |R_2| + \overbrace{|\Dom \delta_{\vdash}| - |\Image \delta_{\vdash}|}^{\geqslant 0} + \overbrace{|\Dom \delta_{\dashv}| - |\Image \delta_{\dashv}|}^{\geqslant \text{rej}_1 - \text{acc}_2 - |R_2| - |R_1|}
                    \geqslant \\ \geqslant
                n + |R_1| + |R_2| + \text{rej}_1 - \text{acc}_2 - |R_2| - |R_1| = n + \text{rej}_1 - \text{acc}_2.
            \end{multline*}
            That is
            \begin{equation}\label{eq:cycles-have-different-directions-small-first-case-1}
                m \geqslant n + \text{rej}_1 - \text{acc}_2.
            \end{equation}
            \item Let the value of $\text{im}$ be at least $\text{acc}_2 + 1$. Let the states of $C_2$ be enumerated as $C_2 = \{ 0, 1, \ldots, p_2 - 1 \}$. Let also $B_2 = \Image \left( \restr{\delta_{\dashv}}{C_1} \right) \cap C_2$. It is true that $|B_2| = \text{im}$, that is, $|B_2| \geqslant \text{acc}_2 + 1$. For each pair $b \in B_2$ and $a \in A_2$, there exists a string $s_{r_b, a}$ for some residual $r_b$ modulo $p_1$. In the computation on this string, the sDFA first visits the cycle $C_1$ and then comes to the state $b \in C_2$ turning at the right end-marker. The automaton $\mathcal{B}$ reads the string $s_{r_b, a}$ from right to left in the cycle $C_2$ finishing in the state $b + a \bmod{p_2}$. Let the set of states from the cycle $C_2$ be defined in which the sDFA comes at the right end-marker in the computations on the strings $s_{r_b, a}$.
            \begin{equation*}
                T = \set{b + a \bmod{p_2}}{b \in B_2, a \in A_2}
            \end{equation*}
            It is true that this set coincides with the sum $B_2 + A_2$ in $\mathbb{Z}_{p_2}$. Any string $s_{r_b, a}$ must be accepted in the MRFA, hence in the sDFA too, thus, no state in $T$ can be rejecting. Now, it is shown that none of these states can be accepting either. Indeed, fix any state $t \in T$. It is true that the residual $r_b$ is not in $A_1$ for every $b \in B_2$. It is true, because, by the definition of $r_b$, the automaton $\mathcal{B}$ visits the cycle $C_2$ in a state $b$ in the computation on every string $s_{r_b, r}$. Hence, by Claim~\ref{claim:dont_leave_cycle_to_accept}, the residual $r_b$ cannot be in $A_1$, because the computation on the input string $s_{r_b, r}$ does not visit the cycle $C_2$ otherwise. In the computation on any string $s_{r_b, t - b \bmod{p_2}}$, the sDFA comes to the state $b \in C_2$ after a turn at the right end-marker and reads the string finishing in the state $t$. As there are at least $\text{acc}_2 + 1$ different residuals $t - b \bmod{p_2}$, there exists $b'$ such that $t - b' \notin A_2$. The strings $s_{r_{b'}, t - {b'} \bmod{p_2}}$ are not in the language of $\mathcal{B}$, hence they cannot be accepted in the state $t$.
            
            Thus, it has been shown that the automaton can neither accept nor reject in any state of $T$. Hence, each of these states has an outgoing transition at the left end-marker, and the cardinality of $T$ provides a lower bound on the number of such transitions. By the Cauchy--Davenport theorem~\ref{theorem:Cauchy-Davenport}, it follows that
            \begin{equation*}
                |T| \geqslant \min(p_2, |B_2| + |A_2| - 1),
            \end{equation*}
            that is
            \begin{equation*}
                | \Dom \delta_{\vdash} | \geqslant |T| \geqslant \min(p_2, \text{im} + \text{acc}_2 - 1).
            \end{equation*}
            Consider the following cases.
            \begin{enumerate}
                \item Let $p_2 \geqslant \text{im} + \text{acc}_2 - 1$. Then, it is true that
                \begin{align*}
                    | \Dom \delta_{\vdash} | &\geqslant \text{im} + \text{acc}_2 - 1,
                    \\
                    | \Image \delta_{\vdash} | &\leqslant |Q_{+1}| = p_1 + |R_1|,
                    \\
                    | \Dom \delta_{\dashv} | &= \text{dom}_{C_1} + \text{dom}_{R_1} \stackrel{Claim~\ref{claim:Dom-lower-bound}}{\geqslant} \text{rej}_1 + \text{dom}_{R_1},
                    \\
                    | \Image \delta_{\dashv} | &\leqslant \text{im} + |R_2| + \text{dom}_{R_1}.
                \end{align*}
                Therefore,
                \begin{multline*}
                    m
                        \geqslant
                    n + |R_1| + |R_2| + \overbrace{|\Dom \delta_{\vdash}| - |\Image \delta_{\vdash}|}^{\text{im} + \text{acc}_2 - 1 - p_1 - |R_1|}
                        + \\ +
                    \overbrace{|\Dom \delta_{\dashv}| - |\Image \delta_{\dashv}|}^{\geqslant \text{rej}_1 + \text{dom}_{R_1} - \text{im} - |R_2| - \text{dom}_{R_1}}
                        \geqslant
                    n + \bcancel{|R_1|} + \bcancel{|R_2|} 
                        + \\ +
                    \bcancel{\text{im}} + \text{acc}_2 - 1 - p_1 - \bcancel{|R_1|} + \text{rej}_1 + \bcancel{\text{dom}_{R_1}} - \bcancel{\text{im}} - \bcancel{|R_2|} - \bcancel{\text{dom}_{R_1}}
                        = \\ =
                    n + \text{acc}_2 - 1 - p_1 + \text{rej}_1 = n + \text{acc}_2 - \text{acc}_1 - 1.
                \end{multline*}
                And overall,
                \begin{equation}\label{eq:cycles-have-different-directions-small-first-case-2-subcase-1}
                    m \geqslant n + \text{acc}_2 - \text{acc}_1 - 1.
                \end{equation}
                \item Let $p_2 < \text{im} + \text{acc}_2 - 1$. Then $\text{dom}_{C_2} = p_2$, and it is true that
                \begin{align*}
                    | \Dom \delta_{\vdash} | &\geqslant p_2,
                    \\
                    | \Image \delta_{\vdash} | &\leqslant |Q_{+1}| = p_1 + |R_1|.
                \end{align*}
                The bound on the number of states is obtained:
                \begin{multline*}
                    m \geqslant n + |R_1| + \overbrace{|R_2|}^{\geqslant 0} + \overbrace{|\Dom \delta_{\vdash}| - |\Image \delta_{\vdash}|}^{p_2 - p_1 - |R_1|} + \overbrace{|\Dom \delta_{\dashv}| - |\Image \delta_{\dashv}|}^{\geqslant 0}
                        \geqslant \\ \geqslant
                    n + |R_1| + p_2 - p_1 - |R_1| = n + p_2 - p_1.
                \end{multline*}
                That is
                \begin{equation}\label{eq:cycles-have-different-directions-small-first-case-2-subcase-2}
                    m \geqslant n + p_2 - p_1.
                \end{equation}
            \end{enumerate}
        \end{itemize}
        From inequalities~\eqref{eq:cycles-have-different-directions-small-first-case-1},~\eqref{eq:cycles-have-different-directions-small-first-case-2-subcase-1} and~\eqref{eq:cycles-have-different-directions-small-first-case-2-subcase-2}, the desired lower bound on the 2RFA's number of states is obtained.
    \end{proof}

    The last case is left.
    \begin{claim}\label{claim:cycles-have-different-directions-big-cycle-first}
        Let the cycles $C_1$ and $C_2$ have the opposite directions, and let the sDFA visit the cycle $C_2$ before the cycle $C_1$ on its computation on every input string $s_{r_1, r_2}$. Then the 2RFA has at least
        \begin{equation*}
            n + \text{rej}_2 - p_1
        \end{equation*}
        states.
    \end{claim}
    \begin{proof}
        As the automaton $\mathcal{B}$ visits the cycle $C_2$ before the cycle $C_1$ on every input string $s_{r_1, r_2}$, the bound $| \Dom \delta_{\vdash}| \geqslant \text{rej}_2$ holds, by Claim~\ref{claim:Dom-lower-bound}. Also, it is true that $|\Image \delta_{\vdash}| \leqslant |Q_{+1}| = p_1 + |R_1|$. Thus, a lower bound is obtained:
        \begin{multline*}
            m \geqslant n + |R_1| + \overbrace{|R_2|}^{\geqslant 0} + \overbrace{|\Dom \delta_{\vdash}| - |\Image \delta_{\vdash}|}^{\geqslant \text{rej}_2 - p_1 - |R_1|} + \overbrace{|\Dom \delta_{\dashv}| - |\Image \delta_{\dashv}|}^{\geqslant 0}
                \geqslant \\ \geqslant
            n + |R_1| + \text{rej}_2 - p_1 - |R_1| \geqslant n + \text{rej}_2 - p_1.
        \end{multline*}
        That is $m \geqslant n + \text{rej}_2 - p_1$.
    \end{proof}

    The bounds proved in Claim~\ref{claim:both-cycles-have-the-same-direction}, Claim~\ref{claim:cycles-have-different-directions-small-first} and Claim~\ref{claim:cycles-have-different-directions-big-cycle-first} imply the resulting lower bound on the 2RFA's number of states:
    \begin{equation*}
        n + \min \{ \text{rej}_1, \text{rej}_2, \text{rej}_2 - p_1, \text{rej}_1 - \text{acc}_2, \text{acc}_2 - \text{acc}_1 - 1, p_2 - p_1 \}.
    \end{equation*}
    As it is true that $\text{rej}_2 > \text{rej}_2 - p_1$, $\text{rej}_1 > \text{rej}_1 - \text{acc}_2$ and $p_2 - p_1 > \text{rej}_2 - p_1$, the lower bound can be simplified as follows:
    \begin{equation*}
        n + \min \{ \text{rej}_2 - p_1, \text{rej}_1 - \text{acc}_2, \text{acc}_2 - \text{acc}_1 - 1 \}.
    \end{equation*}

    Now, let the values of $\text{rej}_1$, $\text{rej}_2$, $\text{acc}_1$ and $\text{acc}_2$ be defined:
    \begin{align*}
        \text{rej}_1 &= p_2 - p_1, \\
        \text{acc}_1 &= 2p_1 - p_2,\\
        \text{rej}_2 &= p_2 - \frac{p_1 + 1}{2}, \\
        \text{acc}_2 &= \frac{p_1 + 1}{2}.
    \end{align*}
    To see that the definition is correct, note that for each $i \in \{ 1, 2 \}$ the equality $\text{rej}_i + \text{acc}_i = p_i$ holds. It remains to check that all the values defined above are positive.
    \begin{align*}
        p_2 > p_1 \Longrightarrow& \; \text{rej}_1 = p_2 - p_1 > 0, \\
        2p_1 > p_2 \Longrightarrow& \; \text{acc}_1 = 2p_1 - p_2 > 0,\\
        p_2 \geqslant p_1 + 1 > \frac{1}{2}p_1 + \frac{1}{2} \Longrightarrow& \;\text{rej}_2 = p_2 - \frac{p_1 + 1}{2} > 0, \\
        & \; \text{acc}_2 = \frac{p_1 + 1}{2} > 0.
    \end{align*}
    By substituting $\text{rej}_2$, $\text{rej}_1$, $\text{acc}_2$ and $\text{acc}_1$, the following expression is obtained:
    \begin{equation*}
        n + \min\{ p_2 - \frac{p_1 + 1}{2} - p_1, p_2 - p_1 - \frac{p_1 + 1}{2}, \frac{p_1 + 1}{2} - 2p_1 + p_2 - 1 \}.
    \end{equation*}
    All elements of the set over which the minimum is taken are equal to $p_2 - \frac{3}{2}p_1 - \frac{1}{2}$, hence the resulting lower bound on the number of states in the 2RFA is as follows:
    \begin{equation*}
        m \geqslant n + p_2 - \frac{3}{2}p_1 - \frac{1}{2} = 2n - \frac{5}{2}p_1 - \frac{1}{2}.
    \end{equation*}
    This is the desired lower bound on the number of states of the minimal 2RFA recognizing the language of the given MRFA with $n = p_1 + p_2$ states.
\end{proof}

The next step is to prove a lower bound on the complexity of the MRFA to 2RFA transformation for arbitrary $n$. First, an estimation of the interval's length between consecutive primes is needed which was obtained by Baker et al.~\cite{Baker}.
\begin{theorem}[Baker et al.~\cite{Baker}]\label{theorem:primes-distirbution}
    For all $x > x_0$, the interval $[x - x^{0.525}, x]$ contains prime numbers.
\end{theorem}
The exact value of $x_0$ was not determined, but Baker et al.~\cite{Baker} state that it can be calculated with sufficient effort.

The following theorem thus establishes a lower bound on the complexity of the MRFA to 2RFA transformation.
\begin{theorem}\label{theorem:MRFA-to-2RFA-lower-bound}
    For each $n \geqslant \max(3x_0, 66)$, where $x_0$ is the constant from Theorem~\ref{theorem:primes-distirbution}, there exists an MRFA with $n$ states such that any 2RFA recognizing the same language must have at least
    \begin{equation*}
        \frac{7}{6}n - \frac{13}{2} \left( \frac{2}{3}n \right)^{0.525} - \frac{1}{2}
    \end{equation*}
    states.
\end{theorem}
\begin{proof}
    Fix the minimal and the maximal prime numbers from the interval $\big( \frac{1}{3}n, \frac{2}{3}n - \left( \frac{2}{3}n \right)^{0.525} \big]$ as $p_1$ and $p_2$. Next, it is shown that two different prime numbers always exist.
    \begin{claim}
        For every $n \geqslant \max(3x_0, 66)$, there are at least two different prime numbers in the interval $\big( \frac{1}{3}n, \frac{2}{3}n - \left( \frac{2}{3}n \right)^{0.525} \big]$.
    \end{claim}
    \begin{proof}
        To prove this claim, the following inequality held for every $n \geqslant 66$ is needed:
        \begin{equation*}
            \left( \frac{2}{3}n \right)^{0.525} < \frac{n}{9}.
        \end{equation*}

        Note that
        \begin{equation*}
            \frac{2}{3}n - 2\left( \frac{2}{3}n \right)^{0.525} > \frac{2}{3}n - 3\left( \frac{2}{3}n \right)^{0.525} > \frac{2}{3}n - \frac{1}{3}n = \frac{n}{3} > x_0.
        \end{equation*}
        Thus, there are prime numbers in the intervals $\big[ \frac{2}{3}n - 3\left( \frac{2}{3}n \right)^{0.525}, \frac{2}{3}n - 2\left( \frac{2}{3}n \right)^{0.525} \big]$ and $\big( \frac{2}{3}n - 2\left( \frac{2}{3}n \right)^{0.525}, \frac{2}{3}n - \left( \frac{2}{3}n \right)^{0.525} \big]$, by Theorem~\ref{theorem:primes-distirbution}. It remains to prove that both these intervals are included in the interval $\big( \frac{1}{3}n, \frac{2}{3}n - \left( \frac{2}{3}n \right)^{0.525} \big]$. For this, it is sufficient to prove the inequality
        \begin{equation*}
            \frac{2}{3}n - 3\left( \frac{2}{3}n \right)^{0.525} > \frac{1}{3}n.
        \end{equation*}
        It follows from the proved bound $\left( \frac{2}{3}n \right)^{0.525} < \frac{1}{3}n$.
    \end{proof}

    Thus, choosing the desired prime numbers $p_1$ and $p_2$ in the considered interval is indeed possible. They are distinct and odd, as $n \geqslant 66$. It is also true that $1 < \frac{p_2}{p_1} < 2$, hence there exists an MRFA with $p_1 + p_2$ states such that any 2RFA recognizing the same language must have at least $2(p_1 + p_2) - \frac{5}{2}p_1 - \frac{1}{2}$ states, by Lemma~\ref{lemma:MRFA-to-2RFA-lower-bound-two-cycles-case}.

    The following bounds hold for the numbers $p_1$ and $p_2$.
    \begin{claim}
        It is true that
        \begin{align*}
            p_1 &\leqslant \frac{1}{3}n + \left( \frac{2}{3}n \right)^{0.525},
            \\
            p_2 &\geqslant \frac{2}{3}n - 2\left( \frac{2}{3}n \right)^{0.525}.
        \end{align*}
    \end{claim}
    \begin{proof}
        First, it is shown that
        \begin{align}\label{eq:p_1_and_p_2_bounds-1}
            p_1 - p_1^{0.525} &\leqslant \frac{1}{3}n,
            \\
            \frac{2}{3}n - 2\left( \frac{2}{3}n \right)^{0.525} &\leqslant p_2.
        \end{align}
        Indeed, otherwise, one of the intervals $[p_1 - p_1^{0.525}, p_1]$ and $\big[ \frac{2}{3}n - 2\left( \frac{2}{3}n \right)^{0.525}, \frac{2}{3}n - \left( \frac{2}{3}n \right)^{0.525} \big]$ is included in $\big( \frac{1}{3}n, p_1) \cup (p_2, \frac{2}{3}n - \left( \frac{2}{3}n \right)^{0.525} \big]$, and a smaller $p_1$ or a larger $p_2$ could be chosen from the interval $\big( \frac{1}{3}n, \frac{2}{3}n - \left( \frac{2}{3}n \right)^{0.525} \big]$, by Theorem~\ref{theorem:primes-distirbution}, a contradiction. This already implies the desired bound on $p_2$. To prove the bound on $p_1$, for the sake of contradiction, suppose that $p_1 > \frac{1}{3}n + \left( \frac{2}{3}n \right)^{0.525}$. Then
        \begin{equation*}
            p_1 - \underbrace{p_1^{0.525}}_{< \left( \frac{2}{3}n \right)^{0.525}} > \frac{1}{3}n + \left( \frac{2}{3}n \right)^{0.525} - \left( \frac{2}{3}n \right)^{0.525} = \frac{1}{3}n.
        \end{equation*}
        It has already been shown that this inequality cannot hold, a contradiction.
    \end{proof}
    
    Now, let an MRFA with $n$ states be defined. Let it have the same cycles as the MRFA with $p_1 + p_2$ states from Lemma~\ref{lemma:MRFA-to-2RFA-lower-bound-two-cycles-case}. Let the rest $n - p_1 - p_2$ states form a cycle without initial and accepting states. Note that $p_1 + p_2 \leqslant \frac{1}{3}n + \left( \frac{2}{3}n \right)^{0.525} + \frac{2}{3}n - \left( \frac{2}{3}n \right)^{0.525} = n$, hence, such MRFA indeed can be defined. The languages of the MRFA with $n$ states and of the MRFA with $p_1 + p_2$ states coincide, and any 2RFA recognizing the same language must have at least $2(p_1 + p_2) - \frac{5}{2}p_1 - \frac{1}{2}$ states. Let this value be bounded by a function of $n$:
    \begin{multline*}
        2(p_1 + p_2) - \frac{5}{2}p_1 - \frac{1}{2}
            \geqslant \\ \geqslant
        2\left( \frac{1}{3}n + \frac{2}{3}n - 2\left( \frac{2}{3}n \right)^{0.525}\right) - \frac{5}{2} \left( \frac{1}{3}n + \left( \frac{2}{3}n \right)^{0.525}\right) - \frac{1}{2}
            = \\ =
        2n - 4\left( \frac{2}{3}n \right)^{0.525} - \frac{5}{6}n - \frac{5}{2} \left( \frac{2}{3}n \right)^{0.525} - \frac{1}{2}
            = \\ =
        \frac{7}{6}n - \frac{13}{2} \left( \frac{2}{3}n \right)^{0.525} - \frac{1}{2}.
    \end{multline*}
    The desired lower bound on the 2RFA's number of states is proved.
\end{proof}

The lower bound proved in Theorem~\ref{theorem:MRFA-to-2RFA-lower-bound} depends on the bound on $d_n = p_{n + 1} - p_n$, the gap between two consecutive primes. Baker et al.~\cite{Baker} obtained the bound $d_n \leqslant p_{n + 1}^{0.525}$, but the threshold $x_0$ beyond which this bound holds was not given explicitly and may be very large. Further improvements to the upper bound on $d_n$ will also yield improvements to the lower bound on the complexity of the MRFA to 2RFA transformation. For example, Carneiro et al.~\cite{Carneiro} showed that the Riemann hypothesis implies the following bound on $d_n$.
\begin{theorem}[Carneiro et al.~\cite{Carneiro}]
    Assume the Riemann hypothesis. Then, for $x \geqslant 4$, there is always a prime number in the interval $[x, x + \frac{22}{25} \sqrt{x} \ln x]$.
\end{theorem}
Due to this theorem, the lower bound on the transformation of MRFA to 2RFA can be impoved to $\frac{7}{6}n - O(\sqrt{n}\log n)$ or, more precisely, to $\frac{7}{6}n - 5\sqrt{n}\log n + 2 \sqrt{n} - \frac{1}{2}$ for each $n \geqslant 1010$.

\section{Conclusion}
The complexity of the MRFA to 2RFA transformation is investigated in this paper. An upper bound of $2n$ for all alphabets and an improved upper bound of $2(n + 1) - O(\sqrt{(n + 1)})$ for the unary alphabet are obtained. The new bound on the complexity of the 2RFA to sDFA transformation is obtained, and then is used to investigate a lower bound on the complexity of the MRFA to 2RFA transformation. It is shown that, in the worst case, 2RFA require $\frac{7}{6}n - O(n^{0.525})$ states. Whether the factor $\frac{7}{6}$ can be improved remains an open question.

\section{Acknowledgement}
The work is supported by the Ministry of Science and Higher Education of the Russian Federation (agreement no. 075--15--2025--343).

\end{document}